\documentclass[twocolumn,aps,pr,superscriptaddress,preprintnumbers,nofootinbib,10pt]{revtex4-2}

\usepackage{graphicx}
\usepackage{amsmath}
\usepackage{amssymb}
\usepackage{color}
\usepackage{xcolor}
\usepackage{booktabs}
\usepackage{hyperref}
\usepackage{enumerate}
\newcommand{\RGZ}{\mathrm{RGZ}}

\hypersetup{
colorlinks=true,
citecolor=blue,
citebordercolor=red,
linktoc=all,
linkcolor=blue,
urlcolor=blue
}

\begin{document}

\title{An infrared-safe renormalization scheme for the Refined Gribov-Zwanziger Action }

\author{N.~Barrios}\email{nbarrios@fing.edu.uy}
\affiliation{
Instituto de F\'\i sica, Facultad de Ingenier\'\i a, Universidad de la Rep\'ublica,
J.H. y Reissig 565, 11000 Montevideo, Uruguay}
\affiliation{UERJ $-$ Universidade do Estado do Rio de Janeiro,\\
Departamento de F\'isica Te\'orica, Rua S\~ao Francisco Xavier 524,\\
20550-900, Maracan\~a, Rio de Janeiro, Brasil}
\author{B.~W.~Mintz}\email{bruno.mintz@uerj.br}
\affiliation{UERJ $-$ Universidade do Estado do Rio de Janeiro,\\
Departamento de F\'isica Te\'orica, Rua S\~ao Francisco Xavier 524,\\
20550-900, Maracan\~a, Rio de Janeiro, Brasil}
\author{L.~F.~Palhares}\email{leticia.palhares@uerj.br}
\affiliation{UERJ $-$ Universidade do Estado do Rio de Janeiro,\\
Departamento de F\'isica Te\'orica, Rua S\~ao Francisco Xavier 524,\\
20550-900, Maracan\~a, Rio de Janeiro, Brasil}
\author{M.~Pel\'aez}\email{mpelaez@fing.edu.uy}
\affiliation{
Instituto de F\'\i sica, Facultad de Ingenier\'\i a, Universidad de la Rep\'ublica,
J.H. y Reissig 565, 11000 Montevideo, Uruguay}

\date{\today}

\begin{abstract}
We study the one-loop renormalization group flow of the Refined
Gribov-Zwanziger (RGZ) action in the Landau gauge, in the full parameter
space $(g^2,m^2,M^2,\lambda^2)$, corresponding to the gauge coupling $g$, the massive parameters $m$ and $M$, related to the gluon condensate and to the condensate of Zwanziger auxiliary fields, respectively, and $\lambda$, associated with the Gribov horizon term and related to the Gribov parameter $\gamma$ by $\lambda^2\propto g \gamma^2$. We show that a consistent infrared-safe
renormalization scheme can be constructed and that there are different regions in the 4-dimensional parameter space in which the theory is both infrared-safe and asymptotically free. In such regions, RGZ perturbation theory in the presence of the Gribov horizon and dimension-two condensates can in principle be defined throughout the whole energy range, connecting UV Yang-Mills behavior to a nontrivial infrared regime.
On the infrared-safe trajectories, the coupling goes to zero logarithmically in the infrared, and both $M^2$ and the Gribov parameter
freeze at finite nonzero values.
\end{abstract}

\maketitle

\section{Introduction}

The renormalization group (RG) is one of the most important tools in
modern theoretical physics, being applied to virtually every field of
physics: from critical phenomena and condensed matter
\cite{Wilson:1973jj,Wilson:1975mb,Fisher:1998kv} to quantum field theory
\cite{Polchinski:1983gv,Berges:2000ew,Dupuis:2020fhh} and quantum
gravity \cite{Reuter:1996cp,Niedermaier:2006wt}, and
even to problems outside physics.
In the realm of the quantum field theories describing the strong nuclear
interaction, perhaps the single most important result obtained with RG
methods is that of asymptotic freedom, first put forward in perturbative
quantum chromodynamics (QCD) by Gross, Wilczek and Politzer
\cite{Gross:1973id,Politzer:1973fx,Gross:1973ju} and confirmed later by
several other methods, including functional ones as Dyson--Schwinger
equations (DSE)
\cite{vonSmekal:1997is,Alkofer:2000wg,Fischer:2002eq,Huber:2018ned}
and the functional renormalization group (FRG)
\cite{Ellwanger:1996wy,Pawlowski:2003hq,Pawlowski:2005xe,Cyrol:2016tym,Dupuis:2020fhh}, as well as Monte Carlo lattice QCD simulations
\cite{Luscher:1993gh,Bruno:2017gxd,FlavourLatticeAveragingGroup:2021npn}. 

If, on the one hand, asymptotic freedom implies a logarithmically
decreasing interaction strength between partons as the energy grows, the
low-energy behavior, on the other hand, points towards an intense
interaction. Such an increase of the interaction strength is understood
as the driving force behind a phenomenon of central importance: the
confinement of quarks and gluons
\cite{Greensite:2011zz,Greensite:2003bk,Brambilla:2014jmp}, which is
generally acknowledged as a nonperturbative effect of QCD.

Although well established in nature, confinement has no unique definition and is associated to complementary criteria \cite{Greensite:2011zz,Greensite:2003bk}. The color flux-tube picture \cite{Wilson:1974sk,Isgur:1984bm,Luscher:2002qv} accounts for excited hadron spectra \cite{Chew:1961ev,Bali:2000gf} and the linearly rising static quark--antiquark potential \cite{Eichten:1974af,Eichten:1978tg,Bali:2000gf} is understood through the lens of the Wilson area law. 
However, the area law can strictly
serve as a smoking gun of confinement only for infinitely massive quarks:
in the presence of dynamical quarks, string breaking sets in and the area
law is lost at large distances \cite{Bali:2005fu}.

An alternative, complementary feature that could be connected to confinement is the violation of K\"all\'en--Lehmann spectral positivity, signaling the absence of the corresponding excitations from the physical spectrum \cite{Kallen:1952zz,Lehmann:1954xi,Kugo:1979gm,Alkofer:2000wg,Greensite:2011zz}. Established for the Landau-gauge gluon propagator in both lattice \cite{Cucchieri:2004mf,Silva:2013maa,Dudal:2018cli} and continuum studies \cite{Alkofer:2000wg,Kondo:2019ywt,Hayashi:2020jzx}, this gauge-dependent criterion provides only a qualitative signal of the absence of the corresponding excitations from
the physical spectrum, rather than a gauge-invariant order parameter for confinement.

Both criteria above single out the infrared (IR) behavior of the
elementary correlation functions of Yang-Mills theory as a privileged
window into confinement. Over the last two decades, large-volume lattice
simulations in the Landau gauge have converged to a rather stable picture
in four dimensions: the gluon propagator is IR suppressed and attains a
finite, nonvanishing value at zero momentum, while the ghost propagator
stays essentially of the free type. This is  the so-called \emph{decoupling}
(or massive) solution
\cite{Cucchieri:2007md,Bogolubsky:2009dc,Oliveira:2012eh,Duarte:2016iko}.
A finite gluon propagator at vanishing momentum entails the dynamical
generation of a gluon mass scale,
an intrinsically nonperturbative feature which is also found in continuum
functional approaches \cite{Cornwall:1981zr,Aguilar:2008xm,Binosi:2009qm,Aguilar:2015bud,Papavassiliou:2022wrb,Fischer:2008uz,Huber:2018ned,Maas:2011se}.

Nonperturbative effects call for nonperturbative methods. Besides the
first-principles functional approaches already mentioned -- DSE and FRG -- a complementary and remarkably economical strategy consists in working
with effective models that encode the dynamically generated mass scales
directly in the tree-level action, so that the IR regime becomes
accessible to a controlled perturbative expansion. The best-known example
is the Curci--Ferrari (CF) model \cite{Curci:1976bt}, in which a gluon
mass term is added to the Landau-gauge Faddeev--Popov action; one- and
two-loop calculations in this framework within an infrared-safe renormalization scheme reproduce lattice propagators and
vertices with surprising accuracy
\cite{Tissier:2010ts,Tissier:2011ey,Pelaez:2013cpa,Reinosa:2017qtf,Gracey:2019xom,Barrios:2021cks,Barrios:2024idr,Pelaez:2021tpq,Barrios:2020ubx,Barrios:2022hzr, Pelaez:2014mxa, Pelaez:2015tba, Figueroa:2021sjm,Levy:2026xbr, Azevedo:2026dzc}.
A closely related proposal is the screened massive expansion of Siringo
and Comitini, in which a mass term is added to the propagator and
subtracted from the interaction, leaving the original action unchanged
\cite{Siringo:2015wtx,Siringo:2019qwx,Comitini:2020ozt}. 

The Refined
Gribov--Zwanziger (RGZ) theory, which is the subject of this work, sits
somewhere between such effective models and the functional methods: its
mass parameters are not put in by hand, but rather originate from the
restriction of the functional integral to the Gribov region and from the
formation of dimension-two condensates.

Indeed, the RGZ framework addresses the Gribov problem arising from the incomplete Faddeev--Popov gauge fixing \cite{Faddeev:1967fc,Gribov:1977wm,Singer:1978dk,vanBaal:1991zw,Sobreiro:2005ec,Vandersickel:2012tz}. Restricting the path integral to the Gribov region through Zwanziger's horizon function yields the local and renormalizable Gribov--Zwanziger (GZ) action \cite{Zwanziger:1988jt,Zwanziger:1989mf,Maggiore:1993wq,DellAntonio:1991mms,Capri:2012wx}. Incorporating dynamically generated dimension-two condensates \cite{Dudal:2005na,Dudal:2007cw,Dudal:2008sp,Dudal:2011gd,Dudal:2019ing} leads to the refined action \(S_{\RGZ}\), characterized by the coupling \(g^2\) and three mass parameters \((m^2,M^2,\lambda^2)\). A BRST-invariant formulation also exists in linear covariant gauges \cite{Capri:2015ixa,Capri:2016aqq,Capri:2017bfd,Capri:2018ijg}.

Already at tree level, the RGZ gluon propagator accurately fits lattice data \cite{Dudal:2010tf,Cucchieri:2011ig,Dudal:2012zx,Dudal:2018cli}. Its Gribov--Stingl form \cite{Stingl:1985hx}, with complex-conjugate poles, entails positivity violation, indirectly linking the Gribov restriction to the confinement interpretation discussed above.

 In fact, RGZ displays many interesting features that could qualify it as a consistent continuous formulation of Yang-Mills quantization in the infrared. As such it could be regarded as a first principles construction that could reach farther into the IR regime and possibly help addressing questions about nonperturbative phenomena.
Even though the study of radiative corrections in RGZ has developed in the last years \cite{Mintz:2017qri,Barrios:2024tzi,deBrito:2024ijh,deBrito:2023mqp,deBrito:2025qkp}, there is still no consistent definition of the perturbation theory around the Gribov horizon background and the dimension-two condensates proving that the framework can indeed be a well-defined  deep-infrared description. To address this point one needs to understand what happens to the RGZ quantum effective action as the typical scale of the system runs towards lower energies and whether the perturbative framework defined around the Gribov horizon in the presence of dimension-two condensates reamins valid in the deep IR.

In particular, previous studies of the RGZ framework have not yet addressed the
renormalization group flow of its parameters. Partial results are
available for the running of the Gribov parameter and for the gap
equation of the (unrefined) GZ theory
\cite{Gracey:2006dr}, as well as
early RG-based arguments concerning the restriction to the Gribov region
\cite{DellAntonio:1989cbz,Zwanziger:1993dh,Zwanziger:2001kw}, but a global
picture of the flow in the full parameter space is still missing. 

The aim
of this paper is to provide such a picture at one loop and prove that there is a well-defined perturbative framework for RGZ that can connect asymptotically free Yang-Mills theory in the ultraviolet to a nontrivial deep infrared model. With this in mind, we propose an
\emph{infrared-safe} scheme (IRS), in direct analogy to what was originally constructed for the Curci--Ferrari model
\cite{Tissier:2011ey,Pelaez:2021tpq,Oribe:2025ezp}.

Our results show that the theory  
allows for the definition of at least one infrared safe scheme (IRS) for RGZ. In the case of vanishing Gribov parameter, not only the action but also this renormalization scheme reduces to the Curci-Ferrari analysis of \cite{Tissier:2011ey}. We also identify domains in the parameter space where the one-loop renormalization group flow is ill-defined: namely, when the anomalous dimensions and beta functions become complex due to the fact that the tree-level propagator poles acquire positive real values, corresponding to tachyonic behavior entering the one-loop integrals. These artefacts are however only encountered within the region where the flow develops large couplings, and are thus outside the strict validity of our one-loop approximation.

Within the regions of parameter space in which the RG flow is well-defined, we identified different kinds of trajectories. 
The regions include positive and
negative values of the gluon condensate squared mass $m^2$, as well as real and complex-conjugate poles. In particular, we show that there is a large volume of the phase space of initial conditions of the flow that allow for infrared-safe asymptotically free trajectories, with a small, perturbative coupling throughout the whole range from UV to IR. 

The boundaries between regions with different trajectories have been mapped, as well as a set of fixed points for the dimensionless couplings of the theory.
In the whole domain in which the flow is well-defined, the ghost anomalous
dimension is negative, so that $M^2$ grows towards the infrared. The
nonrenormalization identities make
$\lambda^4M^2/g^2$ a renormalization group invariant. As a consequence,
there is no fixed point with all four parameters finite and nonzero. 
Besides the Gaussian fixed point, we recover the known CF fixed point \cite{Tissier:2011ey,Pelaez:2021tpq,Oribe:2025ezp} and show that it is unstable towards the formation of RGZ mass scales in the infrared. Furthermore, we also find other two novel fixed points which emerge with Gribov's horizon and lie on the massless auxiliary mass ($M^2=0$) region: one for positive $m^2$ and another one for negative $m^2$. There is also a fourth fixed point for $M^2\to \infty$, that is Curci-Ferrari--like.
On the infrared-safe trajectories, the coupling goes to zero logarithmically in the infrared, $M^2$
freezes at a finite value, and the Gribov parameter freezes with it.

This paper is organized as follows. In Sec.~\ref{sec:rgz}, we give a brief overview of the RGZ model. In Sec.~\ref{sec:IRS}, we define an infrared safe renormalization scheme for RGZ, which leads to the renormalization group equations of Sec.~\ref{sec:reduction}, where the ghost anomalous dimension is also studied in detail.  Sec.~\ref{sec:fixed-points} reports our findings on the RG fixed points of the theory, featuring their locations and also a stability analysis of the RG flow near the fixed points, while, in Sec.~\ref{sec:four-classes}, we describe the different kinds of renormalization group trajectories. Finally, Sec.~\ref{sec:conclusions} is left for our conclusions.

\section{RGZ model}\label{sec:rgz}

Let us now outline the main features of the RGZ model and establish our notation. The pure gauge Yang-Mills $SU(N_c)$ Lagrangian in the Landau gauge reads
\begin{eqnarray}\label{eq:YM-Lagrangian}
    {\cal L}_{YM+Landau} = \frac14 F_{\mu\nu}^{a}F_{\mu\nu}^{a} + \bar c^a{\cal M}^{ab}(A)c^b + ib^a\partial_\mu A_\mu^a,
\end{eqnarray}
where the field strength tensor for the gauge field $A_\mu^a$ is given by $F_{\mu\nu}^{a}:=\partial_\mu A_\nu^a-\partial_\nu A_\mu^a+gf^{abc}A_\mu^bA_\nu^c$ and the Faddeev-Popov (FP) operator in the Landau gauge reads ${\cal M}^{ab}(A):=-\delta^{ab}\partial^2+gf^{abc}A_\rho^c\partial_\rho$.

As shown by Gribov \cite{Gribov:1977wm}, the Faddeev-Popov gauge fixing precedure does not eliminate all gauge copies. Indeed, for any given gauge field configuration $A_\mu^a$, zero modes of the FP operator ${\cal M}(A)$ correspond to spurious gauge copies, which have to be eliminated in a well-defined gauge theory. (Otherwise, these zero modes imply $\det{\cal M}(A)=0$, which breaks down the FP gauge fixing.) Then, one must restrict the gauge field configurations in the path integral so that only those with positive FP operator participate. The avoidance of such zero modes is equivalent to the lack of a pole in the propagator of the ghost fields subject to an external (given) gauge field $A_\mu^a$: this is called the {\it no-pole condition}. The region in the $A_\mu^a$ field space, connected to $A_\mu^a=0$, with ${\cal M}(A)>0$ is called the first Gribov region \cite{Gribov:1977wm,DellAntonio:1989cbz,Vandersickel:2012tz}.

The constraint of the theory to the first Gribov region (i.e., the reinforcement of the no-pole condition) can be implemented by a procedure analogous to a Lagrange multiplier method \cite{Gribov:1977wm,Zwanziger:1989mf,Vandersickel:2012tz,Capri:2012wx}. This corresponds to adding Zwanziger's Horizon Lagrangian
\begin{eqnarray}\label{eq:horizon_nonlocal}
    {\cal L}_H^{n.l.}=g^2\gamma^4 f^{abc}A_\mu^{a}\left(\frac{1}{{\cal M}(A)}\right)^{be}f^{aec}A_\mu^c,
\end{eqnarray}
which is evidently nonlocal, to the Yang-Mills Lagrangian (\ref{eq:YM-Lagrangian}), where $\gamma$ is the Gribov parameter. This form of ${\cal L}_H^{n.l.}$ is obtained by summing an infinite number of perturbative contributions to $1/{\cal M}(A)$ \cite{Gribov:1977wm,Capri:2012wx}. In order to have a local action, Zwanziger proposed the introduction of auxiliary fields $(\bar\varphi_\mu^{ab},\varphi_\mu^{ab},\bar\omega_\mu^{ab}\omega_\mu^{ab})$. With them, the theory can be constrained to the first Gribov region by the action
\begin{eqnarray}\label{eq:GZ-Lagrangian}
    {\cal L}_{GZ} = {\cal L}_{YM+Landau} + {\cal L}_H^{local},
\end{eqnarray}
with
\begin{eqnarray}\label{eq:horizon_local}
    {\cal L}_H^{local} &=& \bar\varphi_\mu^{ab}{\cal M}(A)^{ac}\varphi_\mu^{cb}-
    \bar\omega_\mu^{ab}{\cal M}(A)^{ac}\omega_\mu^{cb}
    \nonumber\\
    &&+\;ig\gamma^2 f^{abc}A_\mu^a(\bar\varphi_\mu^{bc}+\varphi_\mu^{bc}) - D(N_c^2-1)\gamma^4,
\end{eqnarray}
where the complex fields $(\bar\varphi_\mu^{ab},\varphi_\mu^{ab})$ are Bosonic fields and $(\bar\omega_\mu^{ab},\omega_\mu^{ab})$ are Grassmannian, and $D$ is the spacetime dimension. If these auxiliary fields are integrated out, then one goes back to the original Yang-Mills action (\ref{eq:YM-Lagrangian}), plus the nonlocal Horizon Lagrangian (\ref{eq:horizon_nonlocal}). The Lagrangian (\ref{eq:GZ-Lagrangian}) is called the Landau gauge local Gribov-Zwanziger (GZ) action.

The Gribov parameter $\gamma$ in Eqns. (\ref{eq:horizon_nonlocal}) or (\ref{eq:horizon_local}) can be interpreted as a Lagrange multiplier. It can be determined by a gap equation
\begin{eqnarray}\label{eq:GZ-gap-equation}
    \frac{\partial{\cal E}_{vac}}{\partial\gamma}=0,
\end{eqnarray}
where ${\cal E}_{vac}$ is the vacuum energy. Therefore, the Gribov parameter can be ultimately be determined as a function of $\Lambda_{QCD}$ and is not a truly independent parameter of the theory.

As it turns out, the GZ action still misses an important nonperturbative feature of the strong nuclear interaction. Namely, it does not take into account the presence of mass dimension $d_m=2$ condensates, such as $\langle A_\mu^aA_\mu^a\rangle$ and $\langle\bar\varphi_\mu^{ab}\varphi_\mu^{ab}-    \bar\omega_\mu^{ab}\omega_\mu^{ab}\rangle$.  These condensates imply a nonzero value for the gluon propagator in the deep infrared regime, a feature that has been consistently found by different nonperturbative methods \cite{Oliveira:2012eh,Fischer:2020xnb,Aguilar:2019uob,Cyrol:2016tym}. In RGZ, these condensates arise naturally from a careful analysis of the effective potential \cite{Dudal:2008sp,Dudal:2019ing}. In order to constrain the above condensates to their nonzero values, one uses once again the Lagrange multiplier method. Equivalently, one adds to the lagrangian the term
\begin{eqnarray}
    {\cal L}_{cond}=\frac{m^2}{2}A_\mu^a A_\mu^a + M^2(\bar\varphi_\mu^{ab}\varphi_\mu^{ab}-    \bar\omega_\mu^{ab}\omega_\mu^{ab}),
\end{eqnarray}
so that the full RGZ Landau gauge classical Lagrangian reads
\begin{eqnarray}\label{eq:lagrangian-RGZ}
    {\cal L}_{RGZ} = {\cal L}_{GZ}+ {\cal L}_{cond}.
\end{eqnarray}
Even though the Lagrangian (\ref{eq:lagrangian-RGZ}) is not BRST invariant, it is renormalizable to all orders \cite{Zwanziger:1989mf,Dudal:2008sp,bib:nele}, which is a remarkable feature. In this work, we will stay in the Landau gauge, since (\ref{eq:lagrangian-RGZ}) is not BRST invariant. However, local extensions of it to more general covariant gauges have been derived \cite{Capri:2015ixa,Capri:2015nzw,Capri:2016aqq,Capri:2016ovw,Capri:2016aif,Capri:2016gut,Capri:2017bfd,Capri:2017bfd,Capri:2018ijg}. In such extensions, the theory displays an exact BRST invariance. A renormalization group analysis of such BRST invariant theories would be welcome, but is outside the scope of this work. We plan to explore this case in the future.

Before turning our attention to the next section, let us just remark that the Landau gauge RGZ Lagrangian (\ref{eq:lagrangian-RGZ}) can be seen as a sort of generalization of the massive theories of the Curci-Ferrari (CF) type. Indeed, by taking the limit $\gamma\rightarrow0$, one retrieves the CF Lagrangian \cite{Curci:1976bt,Tissier:2010ts,Tissier:2011ey,Pelaez:2013cpa,Reinosa:2017qtf,Gracey:2019xom,Barrios:2021cks,Barrios:2024idr,Pelaez:2021tpq}.

\section{Infrared-safe renormalization scheme}
\label{sec:IRS}

The GZ action is
renormalizable to all orders in perturbation theory in the Landau gauge
\cite{Zwanziger:1988jt,Zwanziger:1989mf,Maggiore:1993wq}. This
property is preserved by the refinement, i.e. by the inclusion of
dimension-two condensates
\cite{Dudal:2005na,Dudal:2007cw,Dudal:2008sp,Vandersickel:2011zc}, as
well as by its extension to linear covariant gauges
\cite{Capri:2015ixa,Capri:2017bfd}.

In this section, we introduce the
renormalization conditions that we will use to investigate the trajectories of the RG flow. Let us first recall the constraints that
the symmetries of the RGZ action impose on the divergent parts of the
renormalization factors, and then define the renormalization scheme
by fixing their finite parts that, as we will see, feature infrared safe (IS) trajectories.

\subsection{Renormalization factors and nonrenormalization identities}
\label{sec:nonren}

We define the bare fields and parameters (denoted by a subscript $0$)
as
\begin{align}
    A_0 &= Z_A^{1/2}A, \quad
    c_0 = Z_c^{1/2}c, \quad
    \bar c_0 = Z_{\bar c}^{1/2}\bar c, \nonumber\\
    \varphi_0 &= Z_\varphi^{1/2}\varphi, \quad
    \bar\varphi_0 = Z_{\bar\varphi}^{1/2}\bar\varphi, \quad
    \omega_0 = Z_\omega^{1/2}\omega,  \nonumber\\
    \bar\omega_0 &= Z_{\bar\omega}^{1/2}\bar\omega, \quad g_0 = Z_g\, g, \quad
    m^2_0 = Z_{m^2}m^2, \nonumber \\
    M^2_0 &= Z_{M^2}M^2, \quad
    \gamma^2_0 = Z_{\gamma^2}\gamma^2 .
    \label{eq:barefields}
\end{align}

At first sight, the theory seems to require a large number of independent
renormalization factors, one for each field and parameter of the theory, as shown in 
\eqref{eq:barefields}. Fortunately, the number of independent Z-factors needed to renormalize the theory is reduced, due to Slavnov-Taylor and
Ward identities. In the case of the Landau gauge, the RGZ action does not require any independent
renormalization factor beyond those of ordinary Yang-Mills theory. In other words, the divergent part of the
$Z$-factors of the localizing fields, the Gribov parameter and the
mass parameters are all fixed in terms of $Z_A$ and $Z_c$
\cite{Zwanziger:1989mf,Dudal:2008sp,Vandersickel:2011zc}. These
relations have been verified by explicit $\overline{\rm MS}$
computations of the GZ renormalization factors at one and two
loops \cite{Gracey:2005cx,Gracey:2006dr,Ford:2009ar}. Explicitly, the
divergent parts of the $Z$-factors satisfy
\begin{align}
    &Z_g \sqrt{Z_A}\,Z_c=1, \label{eq:taylor}\\[2pt]
    &Z_{m^2}Z_A Z_c=1, \label{eq:A2}\\[2pt]
    &Z_c=Z_{\bar{c}},\qquad Z_\varphi=Z_{\bar{\varphi}}=Z_c,\qquad
      Z_{\gamma^2}=Z_{\varphi}^{1/2}, \label{eq:GZ1}\\[2pt]
    &Z_{M^2}=Z_{\varphi}^{-1},\qquad
      Z_\omega^{1/2}=Z_A^{-1/2},\qquad Z_{\bar{\omega}}^{1/2}=Z_g^{-1}.
      \label{eq:GZ2}
\end{align}
These identities constrain only the divergences: they guarantee that
the corresponding combinations of $Z$-factors are finite, but they say
nothing about their finite parts, which are fixed by the choice
of the renormalization scheme.

The renormalization scheme we will introduce in this work extends the relations given by Eqs.~\eqref{eq:taylor}, \eqref{eq:GZ1} and \eqref{eq:GZ2} to include the finite parts as well. This has two consequences. First, let us define 
the very useful quantity $\lambda^4 := 2g^2N_c\gamma^4$. As a result, one gets
\begin{equation}
    Z_{\lambda^4} = Z_g^2\, Z_{\gamma^2}^2 = Z_g^2\,Z_c
    = (Z_AZ_c)^{-1}.
    \label{eq:Zlambda}
\end{equation}
Second,
\begin{equation}
    Z_{M^2}\,Z_{\lambda^4}\,Z_{g^2}^{-1}
    = Z_c^{-1}\,(Z_AZ_c)^{-1}\,Z_c^{2}Z_A = 1,
    \label{eq:ZM2}
\end{equation}
so that $M^2\lambda^4/g^2$ is a renormalization group invariant. Note
that neither relation uses Eq. \eqref{eq:A2}.

\subsection{Definition of the infrared-safe scheme}

The IS scheme we will use throughout this article is given by the following two conditions.

\emph{(i)} We require that the Taylor identity \eqref{eq:taylor} as well as
the identities \eqref{eq:GZ1}--\eqref{eq:GZ2}, which express the
$Z$-factors of the localizing fields and of the parameters of the RGZ model in
terms of those of the ghost-gluon sector, hold as exact relations among
the complete $Z$-factors, finite parts included. This means that the full Z-factors obey the identities:
\begin{alignat}{2}
    Z_g Z_A^{1/2} Z_c &= 1, \qquad & Z_{\lambda^4} Z_A Z_\varphi &= 1, \nonumber \\
    Z_c &= Z_{\bar{c}}, & Z_{M^2} Z_\varphi &= 1, \label{eq:exact-ids} \\
    Z_\varphi &= Z_c, & Z_\varphi &= Z_{\bar{\varphi}}. \nonumber
\end{alignat}

This is a
perfectly legitimate choice of the finite parts of the counterterms.
The Taylor scheme of Landau-gauge Yang-Mills
theory employs the same strategy, where $Z_g\sqrt{Z_A}Z_c=1$ is imposed as an exact relation
\cite{vonSmekal:2009ae,Boucaud:2011eh}. On the other hand, we do not extend Eq.
\eqref{eq:A2} to include the finite parts of $Z_{m^2}$, $Z_A$ and $Z_c$. The combination $Z_{m^2}Z_AZ_c$
is still finite, since it stems from the symmetries of the
action, but its finite part is fixed by a different
renormalization condition, that we introduce below. This feature contrasts with the IS
scheme of the CF model, where $Z_{m^2}Z_AZ_c=1$ is imposed exactly.

\emph{(ii)} Once \emph{(i)} is fulfilled, three independent
renormalization factors are left, $Z_A$, $Z_c$ and $Z_{m^2}$. We
fix them by imposing that the transverse and
longitudinal parts of the gluon one-particle irreducible (1PI)
two-point function and the ghost 1PI two-point function acquire their
tree-level form at the renormalization scale $p=\mu_0$:
\begin{align}
    \Gamma^{(2)}_{AA}{}^{\perp}(p=\mu_0)^R &= \mu^2+m^2(\mu_0),
    \label{eq:cond-gluon}\\
    \Gamma^{(2)}_{AA}{}^{\parallel}(p=\mu_0)^R &= m^2(\mu_0),
    \label{eq:cond-long}\\
    \Gamma^{(2)}_{cc}(p=\mu_0)^R &= \mu_0^2.
    \label{eq:cond-ghost}
\end{align}

 In practice, the one-loop calculation of $Z_A$, $Z_c$, and $Z_{m^2}$ requires
obtaining seven amputated one-loop diagrams for the gluon 1PI two-point function 
$\Gamma_{AA}$ and one diagram 
for the ghost $\Gamma_{\bar cc}$. This relatively large number of diagrams (compared to
Yang-Mills or Curci-Ferrari, which would require only three diagrams for the gluon) is due to
the presence of Zwanziger's auxiliary fields $(\bar\varphi,\varphi,\bar\omega,\omega)$
and their mixed propagators \cite{deBrito:2024ijh}. In spite of several attempts to 
simplify it, the resulting expression for $\Gamma_{AA}$ is particularly large. As a result,
the expression for $Z_A$ (and the anomalous dimension $\gamma_A$) is also quite long.

No additional condition is needed for the mixed $A$-$\varphi$ sector:
the finiteness of $\Gamma^{(2)}_{A\varphi}$ is ensured by
$Z_{\gamma^2}=Z_\varphi^{1/2}$ along with Eq. \eqref{eq:taylor}. We
have explicitly checked at one-loop that the same $Z_A$ and $Z_c$ that
render \eqref{eq:cond-gluon}-\eqref{eq:cond-ghost} finite also
renormalize $\Gamma^{(2)}_{A\varphi}$ and
$\Gamma^{(2)}_{\varphi\bar\varphi}$. This is a nontrivial check of
both the identities \eqref{eq:GZ1}--\eqref{eq:GZ2} and the one-loop
1PI functions that we employed in this work.

In the CF model, a Slavnov-Taylor identity relates the longitudinal
part of the gluon two-point function to the ghost dressing function in such a way
that Eq. \eqref{eq:cond-long} follows from Eq. \eqref{eq:cond-ghost} once Eq.
\eqref{eq:A2} is satisfied by the full $Z$-factors. In that case, conditions
\eqref{eq:cond-gluon}--\eqref{eq:cond-ghost} reduce to those of the CF
IS scheme~\cite{Tissier:2011ey}, which has been successfully
used to compute propagators and vertices at one- and two-loop
order \cite{Gracey:2019xom,Barrios:2021cks,Pelaez:2021tpq} and, more
recently, has been extended to Minkowski space-time
\cite{Oribe:2025ezp}. In the RGZ action, this relation does not hold
beyond tree level, and \eqref{eq:cond-long} is a genuine condition that
fixes the finite part of $Z_{m^2}Z_AZ_c$.\footnote{Instead of using condition \eqref{eq:cond-long}, one could require the complete one-loop renormalization factors to obey \eqref{eq:A2}, as in the CF IS renormalization scheme. This
leaves only $Z_A$ and $Z_c$ as independent renormalization factors and yields two renormalization group invariants:
$\lambda^4/m^2$ and $M^2m^2/g^2$, making the analysis of the RG flows much simpler. However, in the RGZ action this choice gives, at fixed parameters,
$\gamma_A \simeq 2\,\frac{g^2}{16\pi^2}\,R_0/\mu^2$ for
$\mu\to0$, with
$R_0=\Pi_A^{\perp}(0)+m^2\,\partial_{p^2}\Pi_c(p^2)\big|_{p=0}$, where
$\Pi_A^{\perp}$ and $\Pi_c$ are the one-loop parts of the transverse
gluon and ghost 1PI two-point functions. $R_0$ vanishes in the CF
model, but not in RGZ. When the running of the parameters is included,
$\gamma_A$ goes to 1 in the infrared along infrared-safe trajectories.
The one-loop correction to $Z_A$ is then of order one, even though the
coupling goes to zero, and this is not a good starting point for
perturbation theory. As we discuss later in this work, when employing Eq. \eqref{eq:cond-long} instead of Eq. \eqref{eq:A2}, the $1/\mu^2$
term is absent and $\gamma_A\to\frac{g^2}{16\pi^2}\,\frac{N_c}{3}$ when $\mu \to 0$, as expected in a 
perturbative analysis.}

As we discuss in detail in subsequent sections, the resulting flow for
the RGZ model admits, for a subset of initial conditions, trajectories
along which the coupling remains finite for all values of $\mu$,
avoiding the typical Landau pole found in the $\overline{\rm MS}$ scheme.

\section{Renormalization group equations}
\label{sec:reduction}
The anomalous dimensions of the gauge and ghost fields are defined as
\begin{equation}
    \gamma_A = \frac{d\log Z_A}{d\log\mu},\qquad
    \gamma_c = \frac{d\log Z_c}{d\log\mu}.
    \label{eq:gammadef}
\end{equation}
In the scheme used here, since $Z_{m^2}$ is independent from $Z_A$ and $Z_c$, we also define
\begin{equation}
    \gamma_{m^2} = \frac{d\log Z_{m^2}}{d\log\mu},
    \label{eq:gammam}
\end{equation}
which is fixed by the renormalization condition on the longitudinal
part of the gluon two-point function.  Using the nonrenormalization
relations \eqref{eq:Zlambda}-\eqref{eq:ZM2}, the RGZ parameters
$(g^2,m^2,M^2,\lambda^2)$ are found to satisfy the equations:
\begin{subequations}
\label{eq:RGE}
\begin{align}
    \frac{\beta_{g^2}}{g^2(\mu)} &= \frac{d\log g^2(\mu)}{d\log\mu} = \gamma_A + 2\gamma_c, \\
    \frac{\beta_{m^2}}{m^2(\mu)} &= \frac{d\log m^2(\mu)}{d\log\mu} = -\gamma_{m^2}, \\
    \frac{\beta_{M^2}}{M^2(\mu)} &= \frac{d\log M^2(\mu)}{d\log\mu} = \gamma_c, \\
    \frac{\beta_{\lambda^2}}{\lambda^2(\mu)} &= \frac{d\log \lambda^2(\mu)}{d\log\mu} = \frac{\gamma_A+\gamma_c}{2}.
\end{align}
\end{subequations}
The right-hand side of Eqs.~\eqref{eq:RGE} involves three
independent anomalous dimensions, $\gamma_A$, $\gamma_c$ and
$\gamma_{m^2}$. The equations for $g^2$, $M^2$ and $\lambda^2$ depend
only on $\gamma_A$ and $\gamma_c$, so one of these three equations
can be replaced by an algebraic relation between the parameters.

Combining the equations for $g^2$, $M^2$ and $\lambda^2$ we get,
\begin{equation}
    \gamma_A+2\gamma_c = \frac{\beta_{g^2}}{g^2(\mu)}
    = 2\,\frac{\beta_{\lambda^2}}{\lambda^2(\mu)}+\frac{\beta_{M^2}}{M^2(\mu)}.
\end{equation}
As a consequence,
\begin{equation}
\label{eq:invariant}
    \frac{\lambda^4(\mu)\,M^2(\mu)}{g^2(\mu)}
    = \frac{\lambda^4(\mu_0)\,M^2(\mu_0)}{g^2(\mu_0)} = J
    = \text{const},
\end{equation}
with $\mu_0$ an arbitrary renormalization scale.
The RG flow is therefore fully determined by solving three of the
four equations in~\eqref{eq:RGE}. 
 
In order to study the flow trajectories, it is convenient to turn to
dimensionless parameters. Defining $\tilde a := g^2 N_c/16\pi^2$,
$\tilde m^2 := m^2/\mu^2$, $\tilde M^2 := M^2/\mu^2$, and
$\tilde\lambda^2 := \lambda^2/\mu^2$, the beta
functions read:
\begin{align}
    \beta_{\tilde a} &= \tilde a(\gamma_A+2\gamma_c), \label{eq:beta-g}\\
    \beta_{\tilde m^2} &= -\tilde m^2(\gamma_{m^2}+2), \label{eq:beta-m}\\
    \beta_{\tilde\lambda^2} &= \frac{\tilde\lambda^2}{2}(\gamma_A+\gamma_c-4), \label{eq:beta-lambda}\\
    \beta_{\tilde M^2} &= \tilde M^2(\gamma_c-2), \label{eq:beta-M}
\end{align}

\subsection{Domain of the flow}
\label{sec:domain}

Nothing in Eqs.~\eqref{eq:beta-g}--\eqref{eq:beta-M} requires $m^2$ to be positive. The flow
is defined wherever the one-loop anomalous dimensions are real and
finite. Diagramatically, it is clear that the anomalous dimensions are real provided that the propagators that enter into the loops appearing in the 1PI two-point functions are real and  analytic in the domain of integration.
 Moreover, the one-loop expressions for the diagrams and their derivatives (which enter the formulas for the anomalous dimensions) have plenty of square roots and logarithms with different arguments, giving rise to a large set of complex cuts in the domain of these functions. It is convenient, then, to analyze the behavior of the tree-level propagators as the full parameter space is probed. These are given by:

\begin{align}
  \langle A^a_\mu A^b_\nu\rangle
    &= \delta^{ab} P_{\mu\nu}\, \frac{p^2+M^2}{\Delta} ,
    \label{eq:prop-AA}\\
  \langle A^a_\mu \varphi^{bc}_\nu\rangle
    &= \langle A^a_\mu \bar\varphi^{bc}_\nu\rangle
     = -g\gamma^2 f^{abc}\, \frac{P_{\mu\nu}}{\Delta} ,
    \label{eq:prop-Aphi}\\
  \langle \varphi^{ab}_\mu \bar\varphi^{cd}_\nu\rangle
    &= \frac{1}{p^2+M^2}
       \Big[ -\delta^{ac}\delta^{bd}\delta_{\mu\nu} \notag\\
    &\qquad + g^2\gamma^4 f^{abe}f^{cde}\, \frac{P_{\mu\nu}}{\Delta} \Big] ,
    \label{eq:prop-phiphibar}\\
  \langle \varphi^{ab}_\mu \varphi^{cd}_\nu\rangle
    &= \langle \bar\varphi^{ab}_\mu \bar\varphi^{cd}_\nu\rangle \notag\\
    &= g^2\gamma^4 f^{abe}f^{cde}\, \frac{P_{\mu\nu}}{(p^2+M^2)\,\Delta} ,
    \label{eq:prop-phiphi}
\end{align}
with
\begin{gather}
  P_{\mu\nu} = \delta_{\mu\nu} - \frac{p_\mu p_\nu}{p^2} ,
  \qquad \lambda^4 = 2g^2N\gamma^4 , \notag\\
  \Delta = (p^2+m^2)(p^2+M^2) + \lambda^4 .
  \label{eq:defs}
\end{gather}

(For more details on the Feynman rules of the RGZ theory, see Appendix \ref{app:Feynman-rules}.) 
In the RGZ action, $M^2>0$ and $\lambda^2>0$, whereas $m^2$ is a real quantity. Therefore, specifically when $m^2<0$, the denominator $\Delta(p^2)$ can vanish, producing poles in the propagators above and, as a result, generating imaginary parts in the Feynman diagrams that are not accompanied by their complex-conjugate contributions.
This determines exactly the region of parameter space in which the flow becomes ill-defined.

The denominator 
$\Delta(p^2)$ can be written as $\Delta(p^2)=(p^2+\mu_+^2)(p^2+\mu_-^2)$ and has two roots, at $p^2=-\mu_{\pm}^2$, with: 
\begin{equation}
\mu_\pm^2 = \frac{1}{2}\Big[m^2 + M^2 \pm \sqrt{(m^2 - M^2)^2 - 4\lambda^4}\,\Big]    \,.
\end{equation}
We can distinguish four cases (considering only $M^2>0$ and $\lambda^2>0$):
\begin{enumerate}
    \item $\lambda^4>(M^2-m^2)^2/4$: $\mu_\pm^2$ are complex conjugate. Thus, $\Delta(p^2)>0$ for all $p^2$ and all anomalous dimensions are well defined.\footnote{When the poles are complex conjugates ($4\lambda^4>(m^2-M^2)^2$), the residues in a partial fraction decomposition of the propagator will also be complex-conjugates, i.e. $R_-=R_+^*$. Then, as we shall see below (cf. Eq.~\eqref{eq:gammaCCF}), since the ghost anomalous dimension in the Curci-Ferrari limit is a real-analytic
function of its argument, $\gamma_c^{CF}(\tilde\mu_-^2)
=[\gamma_c^{CF}(\tilde\mu_+^2)]^*$, so that
\begin{equation}
\gamma_c^{RGZ} = 2\,\mathrm{Re}\!\left[R_+\gamma_c^{CF}(\tilde\mu_+^2)\right]
\label{eq:gammac-complex}
\end{equation}
is real, whatever the sign of $\mathrm{Re}[\mu_\pm^2]=(m^2+M^2)/2$.}
    \item $-m^2M^2<\lambda^4\leq(M^2-m^2)^2/4$ and $m^2+M^2>0$: both roots of $\Delta$ are real and negative, i.e. $ \mu_\pm^2>0$. As a consequence, $\Delta(p^2)>0$ for all $p^2>0$, which corresponds to the domain of our Euclidean momentum integral. All anomalous dimensions are well defined.

    \item $\lambda^4<-m^2M^2$: $\mu_\pm^2$ are real and have opposite sign. $1/\Delta(p^2)$ develops one real, tachyon pole in the Euclidean domain. Since the one loop expressions contain $\log (\mu_{\pm})$, the anomalous dimensions become complex. 
        \item $-m^2M^2<\lambda^4\leq(M^2-m^2)^2/4$ and $m^2+M^2<0$: both roots of $\Delta$ are real and positive, i.e. $ \mu_\pm^2<0$. As a consequence, $1/\Delta(p^2)$ develops two real, tachyon poles in the Euclidean domain and the anomalous dimensions are complex again in this case.
\end{enumerate}

Putting cases 1 and 2 together, the anomalous dimensions are then  real and finite when
\begin{equation}
m^2>-m_c^2,\qquad
m_c^2=\begin{cases}
\lambda^4/M^2, & \lambda^2\leq M^2,\\[2pt]
2\lambda^2-M^2, & \lambda^2>M^2.
\end{cases}
\label{eq:domain0}
\end{equation}
The first branch is $m^2M^2+\lambda^4>0$, while the second is the line
where the discriminant vanishes with $m^2+M^2<0$.
Condition \eqref{eq:domain0} is homogeneous in the mass parameters, so
it has the same form in the dimensionless variables, and it does not
involve the coupling. The whole flow is defined
in the region \eqref{eq:domain0}. Outside it the beta functions acquire
a large imaginary part.

\begin{figure}[t]
\includegraphics[width=\columnwidth]{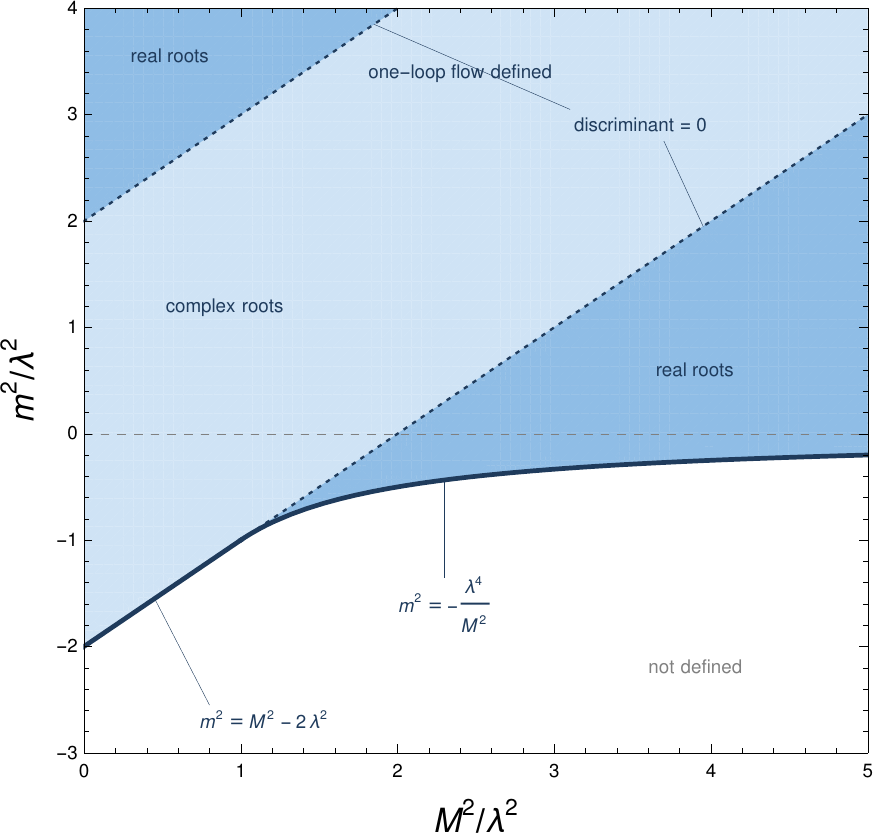}
\caption{Region of the mass parameters where the one-loop flow is
defined (shaded), with $\lambda$ as the unit of mass. The dotted lines
separates real from complex-conjugate poles; in the darker band the poles in $p^2$ are both real and negative. The
dashed line corresponds to $m^2=0$. }
\label{fig:domain}
\end{figure}

Figure~\ref{fig:domain} shows the allowed region in the plane of
$M^2/\lambda^2$ and $m^2/\lambda^2$. The solid curve is the boundary
of Eq.~\eqref{eq:domain0}: the straight line $m^2=M^2-2\lambda^2$ for
$M^2<\lambda^2$, and the hyperbola $m^2=-\lambda^4/M^2$ for
$M^2>\lambda^2$. The dotted line marks a vanishing discriminant,
$(M^2-m^2)^2=4\lambda^4$: below it the poles are real, above it they
are complex. For $M^2<\lambda^2$ the poles become real only once their
sum is already negative, so the dotted line coincides with the boundary
of the domain. For $M^2>\lambda^2$ there is a band of negative $m^2$
with real positive poles, bounded from below by the hyperbola. As
$\lambda\to0$ the allowed region shrinks to $m^2>0$.

\subsection{Ghost anomalous dimension and $M^2$ infrared behavior}\label{sec:gammac}

To study the renormalization group flow as well as the fixed points of the theory, it is convenient to begin by analyzing the anomalous dimension of the ghost, which appears in three of the four $\beta$-functions, defined by Eqs. \eqref{eq:beta-g}--\eqref{eq:beta-M}.

At one loop $\gamma_c$ follows from a single diagram, in which the
ghost self-energy is dressed by a gluon propagator. Taking into account that the tree-level RGZ gluon propagator can be written as a sum of two CF-like propagators,

\begin{align}\label{eq:decomposition}
    D(p^2) &= \frac{p^2+M^2}{(p^2+m^2)(p^2+M^2)+\lambda^4}\\ \nonumber
    &= \frac{R_+}{p^2+\mu_+^2} + \frac{R_-}{p^2+\mu_-^2},
\end{align}
where 
\begin{align}
      \mu_\pm^2 &= \frac{m^2+M^2\pm\sqrt{(m^2-M^2)^2-4\lambda^4}}{2},
    \qquad \\
    R_\pm &= \pm\frac{\mu_\pm^2-M^2}{\mu_+^2-\mu_-^2},
    \label{eq:poles}
\end{align}
and that the ghost 1PI two-point function renormalizes with the same condition as in the IS renormalization scheme of the CF model, $\Gamma_{c\bar c}(p=\mu)=\mu^2$, the decomposition \eqref{eq:decomposition}
translates directly to the ghost anomalous dimension,
\begin{equation}
\label{eq:gammaRGZ}
    \gamma_c^{RGZ} = R_+\,\gamma_c^{CF}(\tilde\mu_+^2)
    + R_-\,\gamma_c^{CF}(\tilde\mu_-^2),
\end{equation}
where $\tilde\mu_\pm=\mu_\pm/\mu$. 
Writing $\gamma_c$ in this way is useful, as the CF ghost anomalous dimension depends on a single
parameter and takes a simple known form in the IS scheme,
\begin{align}
\label{eq:gammaCCF}
    \gamma_c^{CF}(\tilde m^2)& = -\frac{N_c g^2 \tilde m^4}{32\pi^2}\left[
    \frac{\log(\tilde m^2)}{\tilde m^6}
    +\frac{2(1+\tilde m^2)}{\tilde m^4}\right.\nonumber\\
    & \left.+\Big(\tfrac{1}{\tilde m^2}-2\Big)\Big(\tfrac{1}{\tilde m^2}+1\Big)^2
    \log\Big(\tfrac{1}{\tilde m^2}+1\Big)\right].
\end{align}

\begin{figure}[t]
    \centering
    \includegraphics[width=0.9\linewidth]{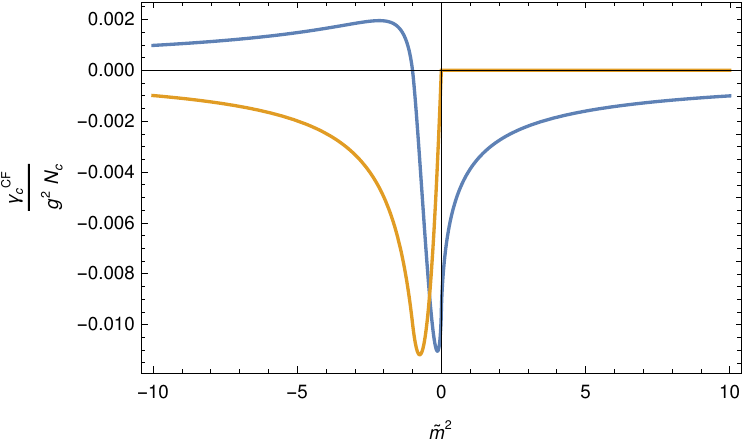}
    \caption{Real (blue) and imaginary (yellow) part of
    $\gamma_c^{CF}/(g^2 N_c)$.}
    \label{fig:gammaCCF}
\end{figure}

\begin{figure}[t]
    \centering
    \includegraphics[width=0.9\linewidth]{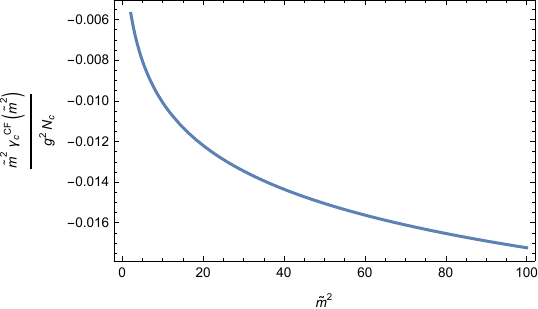}
    \caption{$\tilde m^2\gamma_c^{CF}(\tilde m^2)$ is monotonically
    decreasing.}
    \label{fig:mt2gammaCF}
\end{figure}

\begin{figure}[t]
    \centering
    \includegraphics[width=0.9\linewidth]{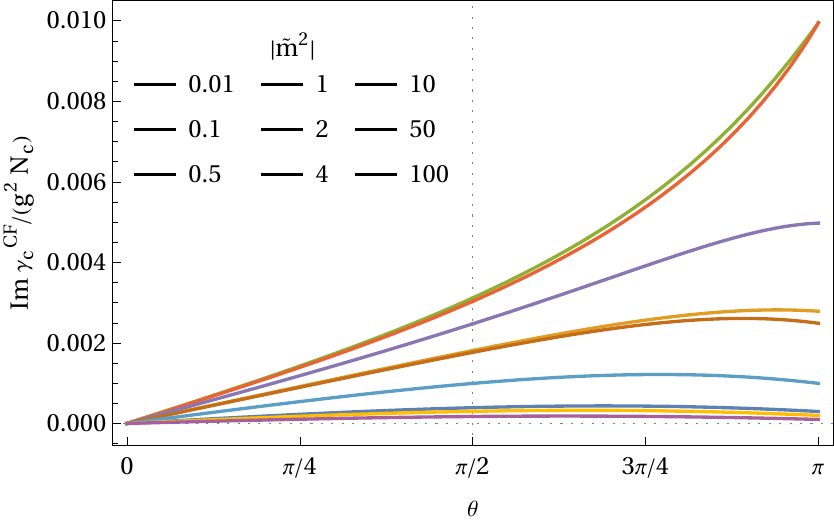}\\
    \includegraphics[width=0.9\linewidth]{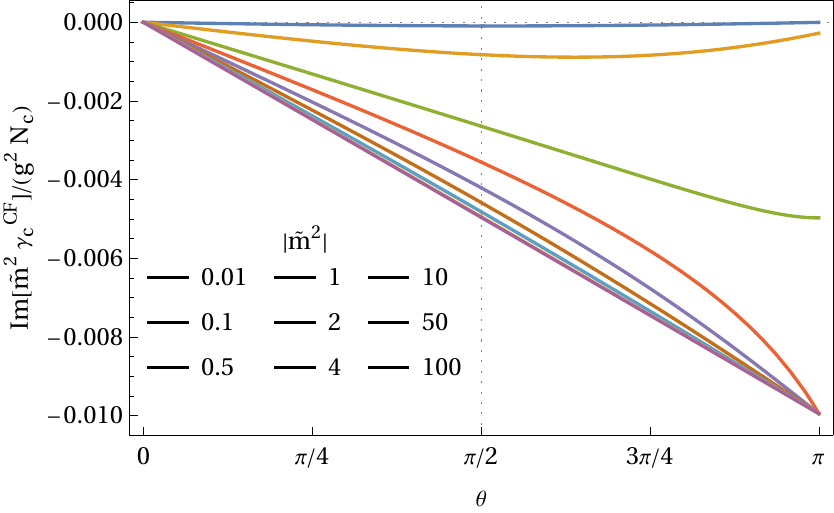}
    \caption{Imaginary part of $\gamma_c^{CF}$ (top) and imaginary part of
    $\tilde m^2\gamma_c^{CF}$ (bottom), for $\tilde m^2 = |\tilde m^2|
    e^{i\theta}$ with $\theta\in[0,\pi]$, for several values of
    $|\tilde m^2|$. The dotted line marks $\theta=\pi/2$. The first is
    positive and the second negative in the whole upper half plane.}
    \label{fig:compleximmt2gamma}
\end{figure}

In what follows, we will concentrate particularly on the sign of $\gamma_c$, which is negative in the whole region
\eqref{eq:domain0}, for $M^2>0$ and any sign of $m^2$. Two properties of the result \eqref{eq:gammaCCF} will be employed to that end.
First, $\gamma_c^{CF}(\tilde m^2)$ is real, negative and monotonically
increasing for $\tilde m^2>0$, as shown in Fig.~\ref{fig:gammaCCF}.
Second, the combination $\tilde m^2\gamma_c^{CF}(\tilde m^2)$ is
monotonically decreasing, see Fig.~\ref{fig:mt2gammaCF}; it
vanishes as $\tilde m^2\to0$ and behaves as
$-N_c g^2(6\log\tilde m^2+5)/(192\pi^2)$ for $\tilde m^2\to\infty$.
The continuation to complex $\tilde m^2$, needed when the poles
$\mu_\pm^2$ form a complex-conjugate pair, is shown in
Fig.~\ref{fig:compleximmt2gamma}.

To determine the sign of $\gamma_c^{RGZ}$, let us consider the cases $4\lambda^4<(m^2-M^2)^2$ and $4\lambda^4>(m^2-M^2)^2$. By using the explicit expressions for $R_+$ and $R_-$, given by Eq.~\eqref{eq:poles}, Eq.~\eqref{eq:gammaRGZ} reads
\begin{align}\label{eq:gammac-split}
    \gamma_c^{RGZ} &=
    \frac{\tilde\mu_+^2\gamma_c^{CF}(\tilde\mu_+^2)
    -\tilde\mu_-^2\gamma_c^{CF}(\tilde\mu_-^2)}
    {\tilde\mu_+^2-\tilde\mu_-^2}\\ \nonumber
   & -\tilde M^2\,
    \frac{\gamma_c^{CF}(\tilde\mu_+^2)-\gamma_c^{CF}(\tilde\mu_-^2)}
    {\tilde\mu_+^2-\tilde\mu_-^2},
\end{align}
with $\tilde \mu_\pm=\mu_\pm^2/\mu^2$. When $4\lambda^4<(m^2-M^2)^2$, the poles $\mu_+^2$ and $\mu_-^2$ are
real and, inside the domain, positive.
Since $\gamma_c^{CF}$ is monotonically increasing for positive
argument, the second term in
Eq.~\eqref{eq:gammac-split} is negative, and we get the bound
\begin{equation}
    \gamma_c^{RGZ} \le
    \frac{\tilde\mu_+^2\gamma_c^{CF}(\tilde\mu_+^2)
    -\tilde\mu_-^2\gamma_c^{CF}(\tilde\mu_-^2)}
    {\tilde\mu_+^2-\tilde\mu_-^2}\le0,
\end{equation}
where the last step uses that $\tilde\mu^2\gamma_c^{CF}(\tilde\mu^2)$
is monotonically decreasing.
When $4\lambda^4>(m^2-M^2)^2$, $\mu_+^2$ and $\mu_-^2$ are complex
conjugates. Choosing $\mathrm{Im}[\tilde\mu_+^2]>0$,
Eqs.~\eqref{eq:gammac-split} and \eqref{eq:gammac-complex} give
\begin{equation}
    \gamma_c^{RGZ}
    \le \frac{1}{\mathrm{Im}[\tilde\mu_+^2]}\,
    \mathrm{Im}\!\left[\tilde\mu_+^2\gamma_c^{CF}(\tilde\mu_+^2)\right]\le0,
\end{equation}
using that $\mathrm{Im}[\gamma_c^{CF}(\tilde\mu_+^2)]>0$ and
$\mathrm{Im}[\tilde\mu_+^2\gamma_c^{CF}(\tilde\mu_+^2)]<0$ in the
whole upper half plane, including the second quadrant, where
$\mathrm{Re}[\mu_\pm^2]<0$ (see Fig.~\ref{fig:compleximmt2gamma}). In
both cases $\gamma_c<0$. The sign of $m^2$ plays no role in the
argument: only $M^2>0$ and condition \eqref{eq:domain0} are used.
In the large $\lambda$ regime, one finds analytically
\begin{align}
    \gamma_c^{RGZ} &= -\frac{N_c\,g^2\mu^2}{64\pi\,\lambda^2}
    + \mathcal O\!\left(\frac{\mu^4}{\lambda^4}\log\frac{\lambda^2}{\mu^2}\right)\nonumber\\
    &= -\frac{\pi\tilde a}{4\tilde\lambda^2}
    + \mathcal O\!\left(\tilde\lambda^{-4}\log\tilde\lambda^2\right)< 0,
    \label{eq:gammac-large-lambda}
\end{align}
consistent with the general result.

From Eq.~\eqref{eq:beta-M}, the beta function of the dimensionful
parameter $M^2$ is simply
\begin{equation}
    \frac{d\log M^2(\mu)}{d\log\mu}
    = \frac{d\log\tilde M^2(\mu)}{d\log\mu}+2 = \gamma_c^{RGZ},
\end{equation}
so as $\gamma_c^{RGZ}<0$, $M(\mu)$ increases towards the infrared.

Although $\gamma_c^{RGZ}<0$ implies that $M^2(\mu)$
initially grows as the energy scale decreases, this growth does not
diverge along infrared-safe trajectories where
 the dimensionless poles
$\tilde\mu_\pm^2$ grow as $\mu\to0$, and from the large $\tilde m^2$
behavior of Eq.~\eqref{eq:gammaCCF} the ghost anomalous dimension goes
to zero as $\mu^2\log\mu$ (see Sec.~\ref{sec:IR}). The integral of $\gamma_c$
over $\log\mu$ is then finite, and $M^2(\mu)$ reaches a finite value
\begin{equation}
    \lim_{\mu\to0} M^2(\mu) = M^2_{\text{IR}} < \infty.
\end{equation}
In this scheme, the other parameters behave differently in the deep
IR. The anomalous dimensions $\gamma_A$ and $\gamma_{m^2}$ do not
vanish faster than $\tilde a$: numerically we find
$\gamma_A\to\tilde a/3$ and $\gamma_{m^2}\to-\tilde a/3$ as $\mu\to0$.
Then $\beta_{\tilde a}\simeq\tilde a^2/3$, so
$\tilde a(\mu)\simeq 3/\log(\mu_0/\mu)$ goes to zero slowly, and
$m^2(\mu)$ and $\lambda^4(\mu)$ become proportional to $\tilde a(\mu)$,
so they also vanish logarithmically. This agrees with the invariant
of Eq.~\eqref{eq:invariant}: since $M^2$ stays finite, $\lambda^4/g^2$
must tend to a constant.

\subsection{Ultraviolet behavior}
\label{sec:UV}

All one-loop results are written in terms of
$\tilde a=g^2N_c/16\pi^2$ and of $\lambda^4=2g^2N_c\gamma^4$, so they
hold for any $N_c$. When $\mu^2$ is much larger than $m^2$, $M^2$ and $\lambda^2$, the
anomalous dimensions take their massless Yang--Mills values in the
Landau gauge,
\begin{equation}
\gamma_A\to-\frac{13}{3}\,\tilde a,\quad
\gamma_c\to-\frac{3}{2}\,\tilde a,\quad
\gamma_{m^2}\to+\frac{35}{6}\,\tilde a .
\label{eq:gammas-UV}
\end{equation}
The flow equations become
\begin{align}
\frac{d\log\tilde a}{d\log\mu}&\to-\frac{22}{3}\,\tilde a,
\nonumber\\
\frac{d\log m^2}{d\log\mu}\to
\frac{d\log\lambda^4}{d\log\mu}&\to-\frac{35}{6}\,\tilde a,
\label{eq:flow-UV}\\
\frac{d\log M^2}{d\log\mu}&\to-\frac{3}{2}\,\tilde a .
\nonumber
\end{align}
The first one is the usual one-loop running with $\beta_0=11N_c/3$.
 
The ultraviolet behavior is fixed by
the coupling alone. If $\tilde a$ is small, it goes to zero as
$3/(22\log\mu)$ and the masses go to zero as powers of $\tilde a$, so
that $\tilde m^2$, $\tilde M^2$ and $\tilde\lambda^4$ vanish with
their canonical dimension, up to logarithms. These are the
asymptotically free trajectories. If $\tilde a$ grows instead, it
diverges at a finite scale with finite masses: a Landau pole. Moreover,
$m^2$ and $\lambda^4$ have the same anomalous dimension in the
ultraviolet, so $\lambda^4/m^2$ does not run there.

\subsection{Infrared behavior}
\label{sec:IR}
 
The closed expression for the ghost anomalous dimension shows that it
vanishes in the infrared, as in the CF model. For
$\mu^2\ll\mu_-^2$,
\begin{equation}
\gamma_c^{RGZ}=\frac{\tilde a\,\mu^2}{2\,m^2_{\rm eff}}
\left[\log\frac{\mu^2}{m^2_{\rm eff}}+\mathcal O(1)\right]
+\mathcal O\!\left(\mu^4\log\mu^2\right),
\label{eq:gc-IR}
\end{equation}
with $m^2_{\rm eff}\equiv m^2+\lambda^4/M^2$. This is the CF result
with $m^2$ replaced by $m^2_{\rm eff}$, the inverse of the tree-level
gluon propagator at zero momentum.
 
The gluon anomalous dimension and the anomalous dimension of the gluon
mass also have the CF form,
\begin{align}
\gamma_A&=\tilde a\left[\frac13+\mathcal O\!\left(\mu^2\right)\right],
\label{eq:gA-IR}\\
\gamma_{m^2}&=-\tilde a\left[\frac13+\mathcal O\!\left(\mu^2\log\mu^2\right)\right].
\label{eq:gm-IR}
\end{align}

The first equation gives
\begin{equation}
\tilde a(\mu)\simeq\frac{3}{\log(\mu_0/\mu)},
\label{eq:a-IR}
\end{equation}
so the coupling vanishes as an inverse logarithm, as in CF. Since
$\tilde a$, $m^2$ and $\lambda^4$ run at the same rate, the ratios
$m^2/\tilde a$ and $\lambda^4/\tilde a$ freeze, and so does
$\lambda^2/m$. Then $m^2$ and $m^2_{\rm eff}$ go to zero like
$1/\log(\mu_0/\mu)$, $\lambda^2$ like $1/\sqrt{\log(\mu_0/\mu)}$, and
$M^2$ freezes at some value $M^2_{\rm IR}$. This agrees with the
invariant $\lambda^4M^2/g^2$. 

In the infrared, the RGZ model behaves very similar to CF, while $M$ freezes and $\lambda^2\sim m$. However, the Gribov parameter itself does not vanish in the infrared. With
$\lambda^4=2g^2N_c\gamma^4$, the invariant of the flow reads
$\lambda^4M^2/g^2=2N_c\gamma^4M^2$, so the product $\gamma^4M^2$ does
not run at all. Since $M^2$ freezes in the infrared, $\gamma^4$
freezes too.

\section{Structure of the fixed points}
\label{sec:fixed-points}

With the general goal of understanding the flow structure and the different types of solutions it allows, the first step is to map the location and properties of fixed points in the whole flow domain of Eq. \ref{eq:domain0} and Figure \ref{fig:domain}.
 
\subsection{Absence of fixed points in the bulk}
 
Suppose all four parameters are finite and nonzero. The
nonrenormalization relations (\ref{eq:ZM2}) say that  the combination
$\lambda^4M^2/g^2$ does not run. In terms of the dimensionless
parameters this means that $\tilde u\equiv\tilde\lambda^4\tilde M^2/\tilde a$
has the trivial beta function $\beta_{\tilde u}=-6\tilde u$, so that
$\tilde u$ decreases monotonically along any trajectory. A fixed point
requires $\tilde u=0$ or $\tilde u=\infty$, which is impossible unless
$\tilde a$, $\tilde M^2$ or $\tilde\lambda^2$ is zero or infinite.

For $\tilde M^2$ we can say more. Equation~\eqref{eq:beta-M} shows that
a fixed point with $\tilde M^2$ finite and nonzero requires
$\gamma_c=2$. Since $\gamma_c\le0$ in the whole domain of the flow
(Sec.~\ref{sec:gammac}), this never happens. Every
nontrivial fixed point therefore has $\tilde M^2=0$ or
$\tilde M^2\to\infty$, independently of the values of $\tilde a$,
$\tilde m^2$ and $\tilde\lambda^2$.
 
\subsection{Trivial and UV fixed points ($g^2\to0$)}
 
As $g\to0$ with the dimensionless masses finite, all anomalous
dimensions vanish and Eqs.~\eqref{eq:beta-m}--\eqref{eq:beta-M} reduce
to $\beta_{\tilde X^2}=-2\tilde X^2$ 
with solution $\tilde X^2(\mu)=c_X/\mu^2$, for $\tilde X^2=g^2,\tilde m^2,\mbox{or }\tilde\lambda^2$. This
gives either the trivial fixed point ($c_X=0$) or the Gaussian
ultraviolet fixed point, reached as $\mu\to\infty$ by the
asymptotically free trajectories of Sec.~\ref{sec:UV}.
 
\subsection{The $\tilde\lambda^2=0$ subspace }
 
\begin{figure}[t]
    \centering    \includegraphics[width=0.9\linewidth]{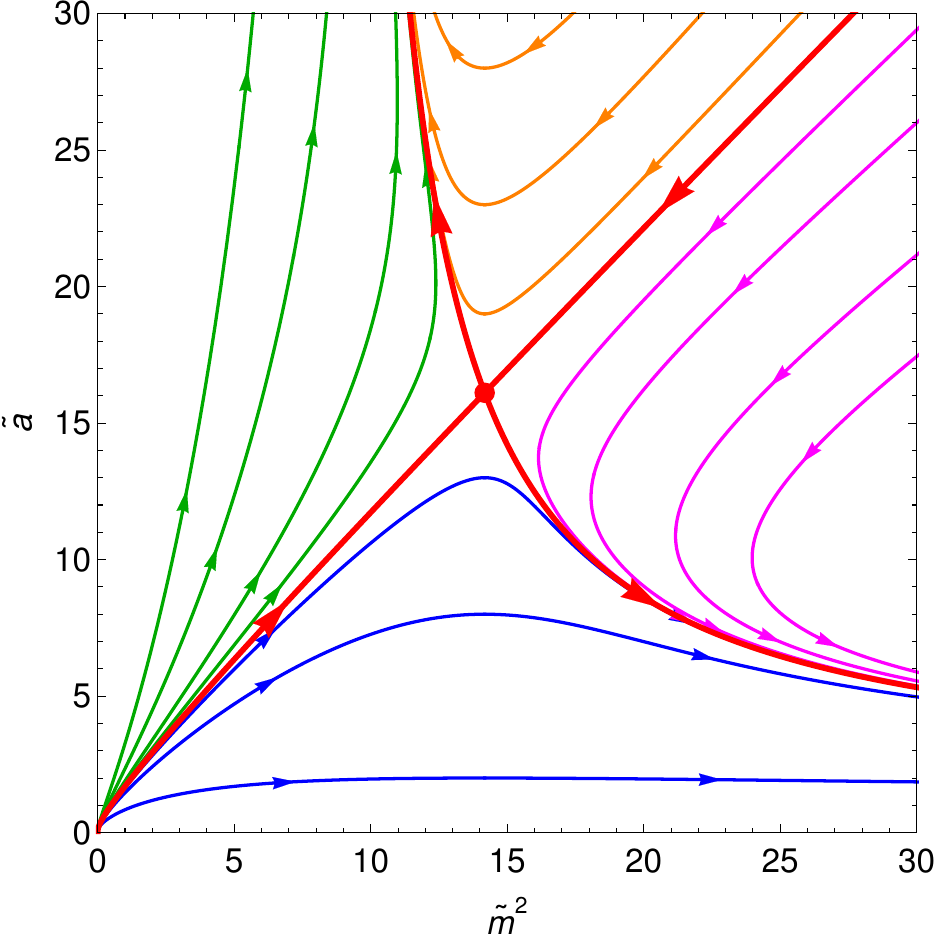}
    \caption{Renormalization group trajectories on the plane
    $\tilde M^2=\tilde\lambda^2=0$. Blue: asymptotically free
    and infrared safe; green: asymptotically free with an infrared
    Landau pole; magenta: ultraviolet Landau pole and infrared safe;
    orange: Landau poles in both directions. Red lines are the
    separatrices. The arrows point towards the infrared.}
    \label{Fig:GZ}
\end{figure}

When $\lambda=0$, the auxiliary fields do not couple to the gluon. The
bosonic fields $\varphi$ and the Grassmann fields $\omega$ have the
same Feynman rules and opposite statistics, so their loops cancel. Also, the mixed propagators involving auxiliary fields vanish, implying that no quantities involving the gluon or FP ghost fields $(\bar c,c)$ may depend on the massive RGZ parameter $M^2$. This way,
the renormalization conditions coincide with those of the CF model. Therefore,
\begin{equation}
\gamma_{X}\bigl(\tilde a,\tilde m^2,\tilde M^2,\tilde\lambda^2=0\bigr)
=\gamma_{X}^{\rm CF}\bigl(\tilde a,\tilde m^2\bigr),
\label{eq:lambda0}
\end{equation}
for $X\in\{A,c,m^2\}$ and any value of $\tilde M^2$. In particular,
$\gamma_{m^2}=-(\gamma_A+\gamma_c)$ holds on this plane, as follows
from $\left.(Z_{m^2}Z_A Z_c)\right|_{\lambda=0}=1$. The flow of
$(\tilde a,\tilde m^2)$ is then exactly two dimensional and has the
CF fixed point of the infrared-safe scheme,
\begin{equation}
(\tilde a^*_{CF},\,\tilde m^{2*}_{CF})=(16.1,\ 14.2),
\label{eq:CFfp}
\end{equation}
a result which agrees with \cite{Reinosa:2017qtf,Gracey:2019xom,Oribe:2025ezp} and can be seen in
Fig.~\ref{Fig:GZ}. The four branches of
the separatrices divide the plane into four regions, which are the
four kinds of trajectories of Sec.~\ref{sec:four-classes}.

Since the flow in the $\tilde\lambda^2=0$ subspace does not depend on $\tilde M^2$, the point
\eqref{eq:CFfp} is a fixed point both for $\tilde M^2=0$ and for
$\tilde M^2\to\infty$. We call these CF$_0$ and CF$_\infty$. They
describe the same theory, since the auxiliary fields are decoupled,
but they differ in the directions in parameter space.

This can be seen by analyzing the behavior of the dimensionless inverse tree-level propagator in the $\tilde M\to \infty$ limit:
\begin{equation}
\frac{D^{-1}(p^2=\mu^2)}{\mu^2}
= 1 + \tilde m^2+\frac{\tilde \lambda^4}{1+\tilde M^2}\,.
\end{equation}
For $\tilde M^2\gg 1$, this expression suggests an asymptotic effective gluon mass parameter of CF-type given by:
\begin{equation}
\tilde m_{\rm eff}^2=\tilde m^2+\frac{\tilde \lambda^4}{\tilde M^2}\,.
\end{equation}

Indeed, in the effective basis defined by 
\begin{equation}
\left(\tilde a, \tilde m^2_{\rm eff}, \frac{\tilde\lambda^4}{\tilde M^2}, \frac{1}{\tilde M^2} \right)\,,
\end{equation}
the CF$_{\infty}$ fixed point reads exactly as CF$_0$ does in the original coordinates $\left(\tilde a, \tilde m^2, \tilde\lambda^4, \tilde M^2 \right)$, namely: $(16.1, 14.2,0,0)$.

This difference matters for the global flow, as will be further discussed below when we address the stability of the nontrivial fixed points. In particular, there are indications that
all critical trajectories in the bulk of RGZ parameter space, i.e. those that separate infrared-safe
trajectories from trajectories that become strongly coupled in the IR, either end up in the infrared at CF$_\infty$ or are driven asymptotically to the wall of the ill-defined region, where the flow becomes singular and complex.

\subsection{Fixed points on the $\tilde M^2=0$ subspace}

The plane $\tilde M^2=0$ is invariant under the flow: a trajectory
that starts on it stays on it, since $\beta_{\tilde M^2}$ vanishes
there with a finite coefficient, Eq.~\eqref{eq:beta-M}. The same is
true of the planes $\tilde a=0$ and $\tilde\lambda^2=0$, although this is not
true of the plane $\tilde m^2=0$ when $\tilde\lambda^2\neq0$. Let us quickly discuss why. Although
$\beta_{\tilde m^2}$ in Eq.~\eqref{eq:beta-m} is formally proportional
to $\tilde m^2$, the anomalous dimension $\gamma_{m^2}$ diverges as
$1/m^2$ for $m^2\to0$. In fact, it is fixed by the condition
\eqref{eq:cond-long} on the longitudinal part of the gluon two-point
function, whose one-loop part does not vanish at $m^2=0$ because of
the horizon term. The product $m^2\gamma_{m^2}$ then stays finite and
$\beta_{m^2}$ does not vanish at $m^2=0$: a gluon mass term is
generated by the flow even if it is absent at some scale, due to the presence of the Gribov horizon. In the CF
model, and on the plane $\tilde\lambda^2=0$, the relation
$\gamma_{m^2}=-(\gamma_A+\gamma_c)$ keeps $\gamma_{m^2}$ finite and
$\tilde m^2=0$ is invariant. This is the renormalization group version
of a known feature of the RGZ framework: once the horizon term is
present, the dimension-two condensate that gives rise to $m^2$ is
dynamically generated \cite{Dudal:2005na,Dudal:2008sp,Dudal:2011gd}.

On the plane $\tilde M^2=0$ the flow of
$(\tilde a,\tilde m^2,\tilde\lambda^4)$ is three dimensional. For
$\tilde\lambda^2=0$ one has the CF fixed point of Eq.~\eqref{eq:CFfp}.
For $\tilde\lambda^2\neq0$ we find another fixed point,
\begin{equation}
(\tilde a^*_{B},\,\tilde m^{2*}_{B},\,\tilde\lambda^{4*}_{B})
=(16.3,\ 3.98,\ 1.30),
\label{eq:Bfp}
\end{equation}
which we call B.

The plane $\tilde M^2=0$ also contains a fixed point with a negative gluon mass,
\begin{equation}
(\tilde a^*_C,\tilde m^{2*}_C,\tilde\lambda^{4*}_C)=(56.9,\,-49.4,\,930),
\label{eq:fpC}
\end{equation}
which we call C.

\begin{figure}[t]
    \centering
    \includegraphics[width=0.95\linewidth]{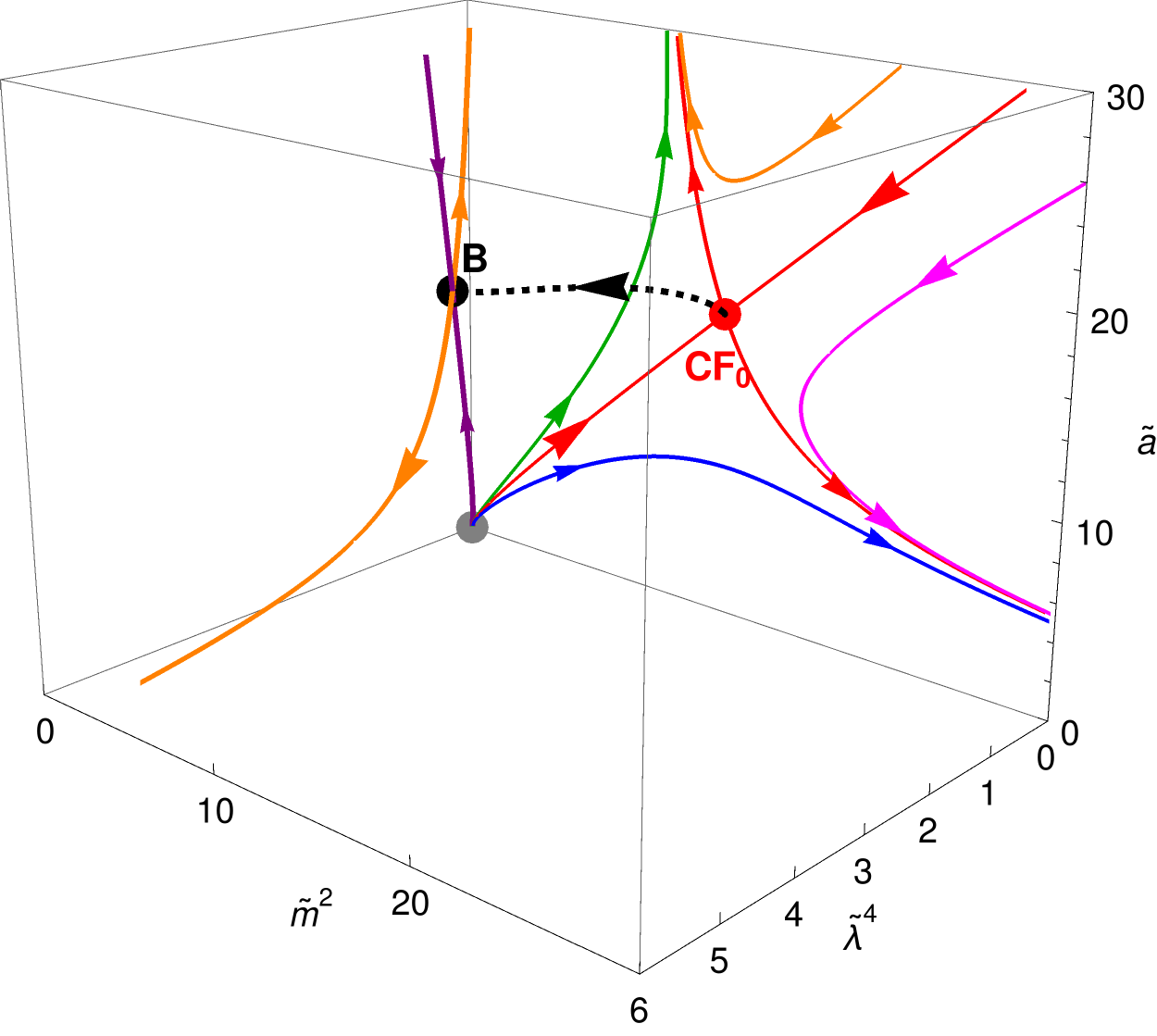}
    \caption{The space $(\tilde m^2,\tilde\lambda^4,\tilde a)$ of the
    invariant plane $\tilde M^2=0$. The back wall $\tilde\lambda^4=0$
    is the CF plane, with CF$_0$ (red circle), its separatrices (red) and
    one trajectory of each kind. The critical point B (black dot) lies inside the bulk; the trajectories
    leaving it (orange), the two reaching it along its most attractive
    direction (purple) and the one connecting CF$_0$ to B (dashed) are
    shown. Arrows point towards the infrared.}
    \label{Fig:cube}
\end{figure}

Figure~\ref{Fig:cube} shows the two fixed points in the space
$(\tilde a,\tilde m^2>0,\tilde\lambda^4)$. The wall $\tilde\lambda^4=0$
is the CF plane, with CF$_0$, its separatrices and one trajectory of
each kind. Note that the critical point B lies in the bulk of the $\tilde M^2$ plane. The two fixed points are connected by a
trajectory that leaves CF$_0$ and ends at B.  The figure also shows the two
trajectories that reach B along its most attractive direction, one
coming from the Gaussian fixed point and the other from an
ultraviolet Landau pole, and the two trajectories that leave B, one
infrared safe and the other ending in a Landau pole.

\subsection{The limit $\tilde M^2\to\infty$}
 
For $\lambda=0$ the fixed points were already discussed above and coincide with those of the CF model, while for $\lambda\neq0$ we find no new fixed point in this limit.

As discussed above, the CF regime can reappear as $\tilde M^2\to\infty$. We denote this limit by $\mathrm{CF}_\infty$ when $\tilde\lambda^2/\tilde M\to0$ and the coupling and effective mass $\tilde m_{\rm eff}^2=\tilde m^2+\tilde\lambda^4/\tilde M^2$ approach the CF values.

\begin{table*}[t]
\caption{\label{table1}Stability analysis in the vicinity of the nontrivial fixed points in the full four-dimensional parameter space. Exponents $\omega$ are the eigenvalues of the Jacobian matrix in Eq. (\ref{eq:Jacobian}).}
\begin{ruledtabular}
\begin{center}
\small
\setlength{\tabcolsep}{3pt}
\renewcommand{\arraystretch}{1.10}
\begin{tabular*}{\linewidth}{@{\extracolsep{\fill}}llcc@{}}
\toprule
\textbf{Point} & \textbf{Direction of perturbation}
 & \textbf{Shrinks in IR, grows in UV} & \textbf{Grows in IR, shrinks in UV}\\
 & & Exponents $\omega>0$ & Exponents $\omega<0$\\
\midrule
$\mathrm{CF}_0$ & Mixed $(\tilde a,\tilde m^2)$ & $+4.6$ & $-1.8$\\
 & Turning on $\tilde\lambda^2$ & --- & $-1$\\
 & Turning on $\tilde M^2$ & --- & $-4$\\
\addlinespace[3pt]
\midrule
\addlinespace[3pt]
$\mathrm B$ & Mixed $(\tilde a,\tilde m^2,\tilde\lambda^2)$ & $+9.97,\ +2.5$ & $-2.9$\\
 & Turning on $\tilde M^2$ & --- & $-6$\\
\addlinespace[3pt]
\midrule
\addlinespace[3pt]
$\mathrm C$ & Mixed $(\tilde a,\tilde m^2,\tilde\lambda^2)$ & $+11.1$ & $-3.3,\ -550$\\
 & Turning on $\tilde M^2$ & --- & $-6$\\
\addlinespace[3pt]
\midrule
\addlinespace[3pt]
$\mathrm{CF}_\infty$ & Mixed $(\tilde a,\tilde m_{\rm eff}^2)$ & $+4.6$ & $-1.8$\\
 & $\tilde\lambda^2/\tilde M$ & $+1$ & ---\\
 & $1/\tilde M^2$ & $+4$ & ---\\
\bottomrule
\end{tabular*}
\end{center}
\end{ruledtabular}
\end{table*}

\subsection{Stability analysis of the fixed points}

After identifying the fixed points in the full parameter space of the theory, a stability analysis of perturbations in the vicinity of these fixed points provides crucial information about the structure of the flow and possible trajectories. In a two-dimensional parameter space, one usually identifies lines (one-dimensional subspaces) that separate the behavior of the flow in disjoint regions. These separatrices can be seen for example in Fig. \ref{Fig:GZ}, in the CF subspace. 

When one studies larger parameter spaces, like the one for RGZ, with four parameters, the analysis of disjoint regions in the bulk can get less clear. Fig. \ref{Fig:cube} illustrates how a small perturbation of the CF$_0$ fixed point introducing a finite Gribov parameter $\tilde\lambda$ grows towards the infrared carrying the system to the bulk fixed point B. This provides evidence that for low enough coupling $\tilde a$ there is a whole volume of parameter space that is both infrared safe and asymptotically free. This picture is established for a subspace of the RGZ theory restricted to the case of massless auxiliary fields, $\tilde M^2=0$. Once one relaxes this restriction, due to the negative sign of the ghost anomalous dimension, the flow will drive the system to a larger $\tilde M^2$ value in the infrared.

A full picture of what happens with small perturbations in the vicinity of each of the four nontrivial fixed points described above can be summarized in Table \ref{table1}. As expected from solutions of the coupled differential equations that constitute the RG flow, changes in the different parameters generally mix throughout the flow. Near a fixed point, the combinations that evolve independently are the eigenvectors $\boldsymbol v_\omega$ of the Jacobian $J$ of the beta functions. Writing the running parameters as $\boldsymbol g$ and $\beta_i=\mathrm d g_i/\mathrm d\log\mu$, we have
\begin{equation}
 J_{ij}=\left.\frac{\partial\beta_i}{\partial g_j}\right|_*,
 \qquad J\boldsymbol v_\omega=\omega\boldsymbol v_\omega,
 \label{eq:Jacobian}
\end{equation}
so that a small initial perturbation $\delta_\omega(\mu_0)$ along the direction of the eigenvector $\boldsymbol v_\omega$ behaves to leading order as a function of the running scale $\mu$ as
\begin{equation}
 \delta_\omega(\mu)\simeq
 \delta_\omega(\mu_0)\left(\frac{\mu}{\mu_0}\right)^\omega.
\end{equation}
The eigenvalue $\omega$ controls the amplitude $\delta_\omega$ along $\boldsymbol v_\omega$. For $\omega>0$ this perturbation shrinks in the IR and grows in the UV. For $\omega<0$ it grows in the IR and shrinks in the UV. In Table \ref{table1} we show the four eigenvalues $\omega$ for each fixed point, classifying them by IR-atractiveness or repulsion and also pointing out the direction of parameter space its associated eigenvector corresponds to.

From the signs of the four eigenvalues of the Jacobian matrix in each case, it is straightforward to see that all four fixed points are saddles. While the fixed points CF$_0$ and C have three negative eigenvalues and one positive, the bulk fixed point for positive $m^2$ (B) displays two positive eigenvalues and two negative. Naturally, CF$_{\infty}$ has the opposite behavior with respect to CF$_0$. The fixed points with only one unstable direction represent a well-defined boundary between different types of trajectory. CF$_0$ and C separate the UV behavior of the trajectories, whereas CF$_{\infty}$ is the only fixed point that can separate the IR behavior in the full four dimensional flow.

This unique feature of the CF$_{\infty}$, with three IR stable directions and only one unstable, indicates that CF$_{\infty}$ is a strong attractor for the IR fate of critical trajectories in the bulk of RGZ parameter space, i.e. those that separate infrared-safe
trajectories from trajectories that become strongly coupled in the IR. 
In the negative $m^2$ region, it competes with the strongly coupled flows that pull the trajectories towards the boundary of the ill-defined region, where the flow becomes singular and complex. Therefore, considering only flows that are IR complete, critical trajectories in the bulk of the RGZ parameter space either end up in the infrared at CF$_\infty$ or are driven asymptotically to the wall of the ill-defined region.

Near CF$_0$, B and C the exponent of $\tilde M^2$ is negative ($-4$, $-6$ and $-6$, respectively),\footnote{At B and C the beta functions contain $\tilde M^2\log\tilde M^2$. For the Jacobian we use $s=-\tilde M^2\log\tilde M^2$. The chain rule gives $\beta_s/s=(1+1/\log\tilde M^2)(\gamma_c-2)\to-6$, preserving the leading exponent.} as a direct consequence of the negative sign of the ghost anomalous dimension. It means that, once perturbed, the flow tends to drive the system away from these fixed points toward large $\tilde M^2$ in the infrared.

One interesting observation is the large value ($-550$) of one of the exponents of the fixed point C, in the negative $m^2$ domain. This highlights the large instability of the flow that happens in the vicinity of C.

\section{Types of trajectories}
\label{sec:four-classes}

Apart from fine-tuned initial conditions that flow to fixed points, we have four types of complete trajectories, characterized by the combination of their UV (asymptotically free or strongly-coupled UV (UV Landau pole)) and IR behavior (infrared safe or strongly-coupled IR (IR Landau pole)). For initial conditions in the negative $m^2$ region, there is also a fifth type of trajectory: the ones  that reach, at a finite scale $\mu_f$ in the IR, the reality wall beyond which the flow becomes ill-defined. It is important to highlight however that those trajectories develop a strong coupling before approaching the reality wall vicinity, so that strictly speaking those ill-defined flow solutions are beyond the validity of our one-loop approximation. 

In what follows, we shall concentrate on the description of asymptotically safe flow trajectories for different initial conditions in the bulk of the RGZ parameter space. In each case, if the initial coupling is increased, keeping all other initial parameters fixed, the trajectory will eventually develop an UV Landau pole as described in Section \ref{sec:UV}.

The representative examples shown below demonstrate the existence of infrared-safe and asymptotically free flow solutions for the RGZ action in Landau gauge for different regions of the four-dimensional parameter space of the theory.

As already discussed in Sec. \ref{sec:IR}, on the infrared-safe trajectories, the coupling goes to zero logarithmically in the infrared, $M^2$
freezes at a finite value, and the Gribov parameter freezes with it.

\subsection{Trajectories with positive squared gluon-condensate mass parameter }
\label{sec:traj-positive}

The
space of initial conditions that generate complete flows splits into four regions according to the UV/IR behavior. Restricting ourselves to initial conditions that produce asymptotic freedom, there are two different types of trajectories. 

Figures~\ref{fig:trajIRsafe} and \ref{fig:trajpole} show the running
of the parameters along two asymptotically free trajectories, one of
each infrared type. The initial conditions are given at $\mu=1$ GeV, which
fixes the units, with $\lambda^4M^2=\tilde a/N_c$,
 and $(\tilde a,m^2,M^2)=(0.9,3,1)$ and
$(6,1,1)$ respectively. 

Towards the ultraviolet both behave as
described in Sec.~\ref{sec:UV}:
the coupling goes to zero as
\begin{equation}
\tilde a \xrightarrow{\mu\to\infty} \frac{3}{22\log\mu}
\end{equation}
and the masses go to zero as powers of $\tilde a$, so
that $\tilde m^2$, $\tilde M^2$ and $\tilde\lambda^4$ vanish with
their canonical dimension, up to logarithms.

Towards the infrared they separate:
\begin{enumerate}[(i)]
\item Infrared safety (Fig.\ref{fig:trajIRsafe}, for  $(\tilde a,m^2,M^2)=(0.9,3,1)$): 
 $\tilde a$ reaches a maximum of order one and then
decreases as in Eq.~\eqref{eq:a-IR}, $M^2$ freezes, and $m^2$ and
$\lambda^4$ follow $\tilde a$ to zero, slowly;
\item IR Landau pole (Fig.\ref{fig:trajpole}, for $(\tilde a,m^2,M^2)=(6,1,1)$): 
$\tilde a$ diverges at a finite scale with the three masses still finite.
\end{enumerate}

\subsection{Trajectories with negative squared gluon-condensate mass }
\label{sec:traj-negative}

\begin{figure}
\centering
\includegraphics[width=0.49\columnwidth]{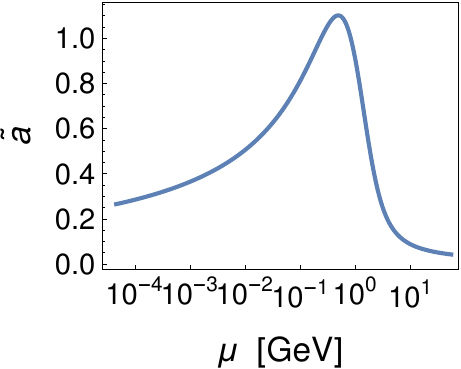}
\includegraphics[width=0.49\columnwidth]{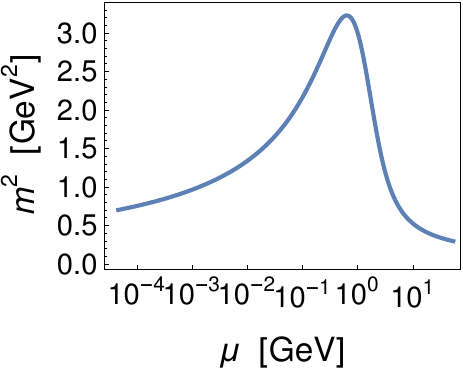}\\
\includegraphics[width=0.49\columnwidth]{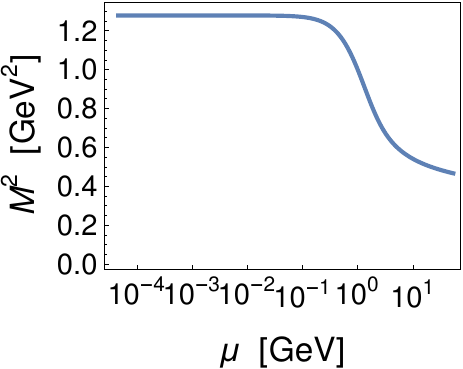}
\includegraphics[width=0.49\columnwidth]{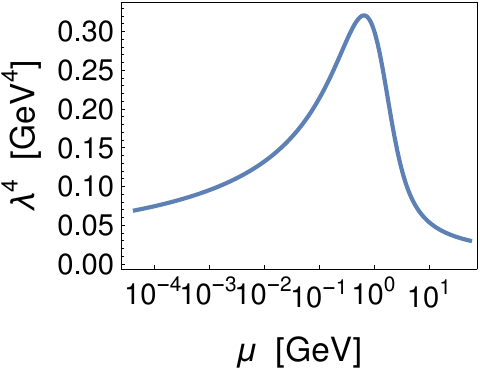}
\caption{{\it Infrared safety with $m^2 >0$}. Running of $\tilde a$, $m^2$, $M^2$ and $\lambda^4$ along an
asymptotically free, infrared-safe trajectory, with
$(\tilde a,m^2,M^2)=(0.9,3,1)$ at $\mu=1$. All numbers are given in powers of GeV.}
\label{fig:trajIRsafe}
\end{figure}

\begin{figure}
\centering
\includegraphics[width=0.49\columnwidth]{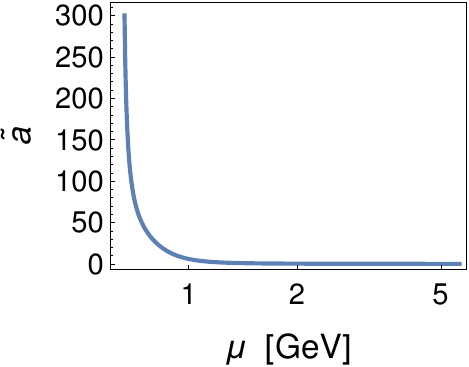}
\includegraphics[width=0.49\columnwidth]{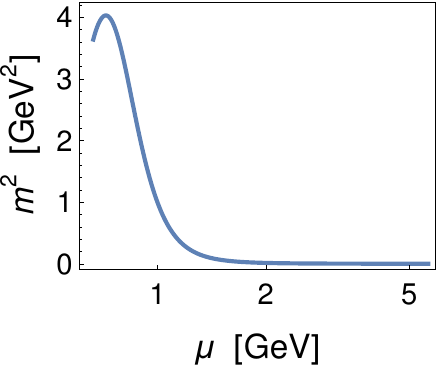}\\
\includegraphics[width=0.49\columnwidth]{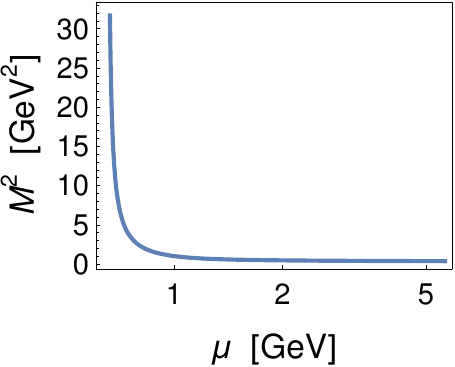}
\includegraphics[width=0.49\columnwidth]{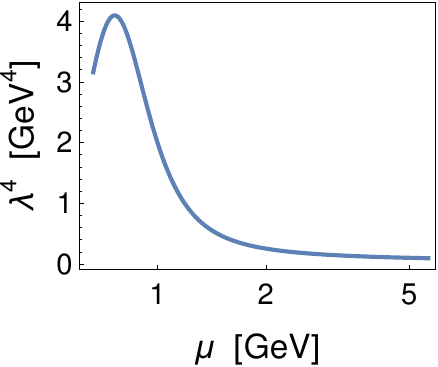}
\caption{{\it IR Landau pole with $m^2 >0$}. Same as Fig.~\ref{fig:trajIRsafe} for an asymptotically free
trajectory with an infrared Landau pole, with
$(\tilde a,m^2,M^2)=(6,1,1)$ at $\mu=1$. All numbers are given in powers of GeV.}
\label{fig:trajpole}
\end{figure}

The domain of the flow, Eq.~\eqref{eq:domain0}, includes negative
values of $m^2$, and these are the values favored by the fits of the
tree-level propagator to lattice data presented in \cite{Dudal:2018cli}. Two features of the flow
decide what happens in this region.

The first is that the sign of $m^2$ is not preserved. With $\lambda\neq 0$ the product
$m^2\gamma_{m^2}$ has a finite limit $c(\tilde M^2,\tilde\lambda^4)$ when
$m^2\to 0$, so that $dm^2/d\log\mu=-2\tilde a\,c\,\mu^2$ does not vanish at
$m^2=0$ and trajectories cross the line $m^2=0$ transversally. For masses of
the order of $\mu$ or larger, $c$ is positive and the crossing goes from
positive to negative $m^2$ towards the ultraviolet. For $\mu^2\gg M^2,\lambda^2$ the limit $c$ is negative but very small, so a
crossing in the opposite direction, from negative to positive $m^2$ towards
the ultraviolet, happens only for trajectories that reach such scales with
$|m^2|\lesssim\lambda^4/\mu^2$.

The second is that the boundary of the domain can be reached by the
flow. There the one-loop beta functions stop being real and the flow
cannot be continued within this scheme. 

As a result, a trajectory that starts with $m^2<0$ is asymptotically
free in the ultraviolet (except for very large couplings, where it has
a Landau pole as in the $m^2>0$ case) and can reach the infrared in
four different ways:
\begin{enumerate}[(i)]
\item $m^2$ becomes positive and the trajectory is
infrared safe; 
\item $m^2$ stays negative and the trajectory is 
infrared safe; 
\item the coupling develops an IR Landau pole; 
\item the trajectory leaves the domain of the flow. 
\end{enumerate}
The second case requires
$\lambda^4>|m^2|M^2$ all along the flow and happens only for small
couplings, for which $\tilde a$ freezes before the flow has time to
push $m^2$ through zero.

\begin{figure}[t]
\centering
\includegraphics[width=0.45\columnwidth]{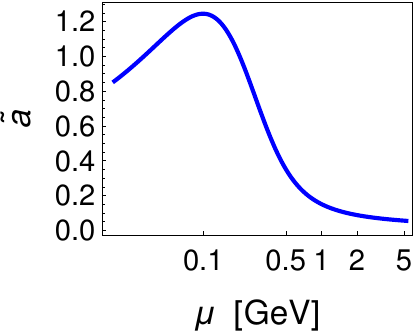}
\includegraphics[width=0.45\columnwidth]{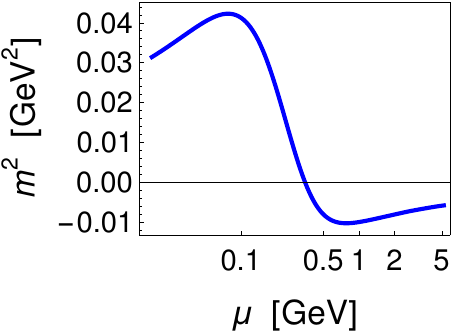}\\
\includegraphics[width=0.45\columnwidth]{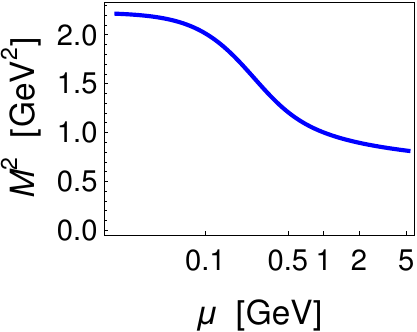}
\includegraphics[width=0.45\columnwidth]{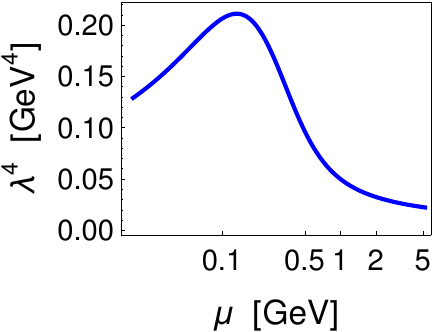}
\caption{{\it Infrared safety with $m^2$ changing sign}. Running of $\tilde a$, $m^2$, $M^2$ and $\lambda^4$ along a
trajectory with $(\tilde a,m^2,M^2)=(0.15,-0.01,1)$ at $\mu=1$. The
gluon mass becomes positive towards the infrared and the trajectory is
infrared safe. All numbers are given in powers of GeV.}
\label{fig:trajneg-safe}
\end{figure}

\begin{figure}[t]
\centering
\includegraphics[width=0.43\columnwidth]{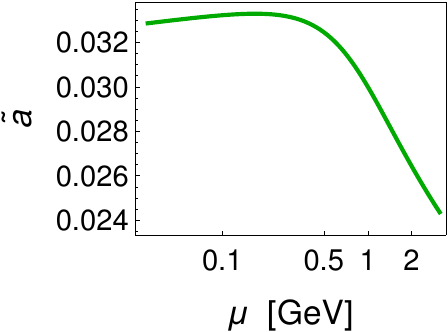}
\includegraphics[width=0.43\columnwidth]{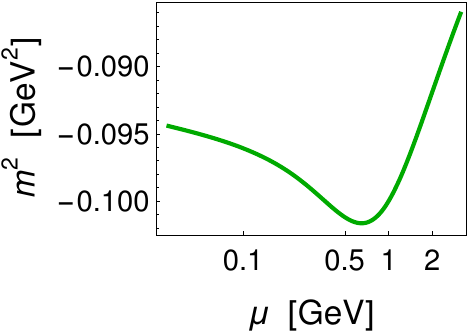}
\\
\includegraphics[width=0.43\columnwidth]{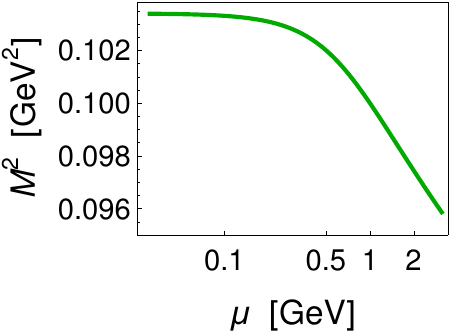}
\includegraphics[width=0.43\columnwidth]{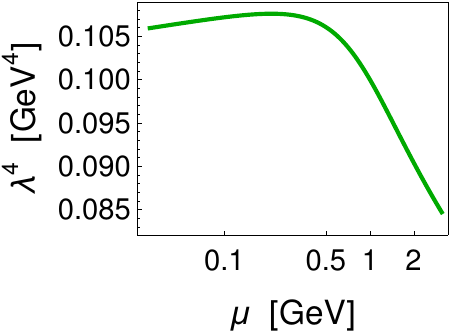}
\caption{{\it Infrared safety with $m^2 <0$ for all $\mu$}. Same as Fig.~\ref{fig:trajneg-safe} for
$(\tilde a,m^2,M^2)=(0.03,-0.1,0.1)$. The trajectory is infrared safe
and $m^2$ stays negative at all scales. All numbers are given in powers of GeV.}
\label{fig:trajneg-safeneg}
\end{figure}

\begin{figure}[t]
\centering
\includegraphics[width=0.49\columnwidth]{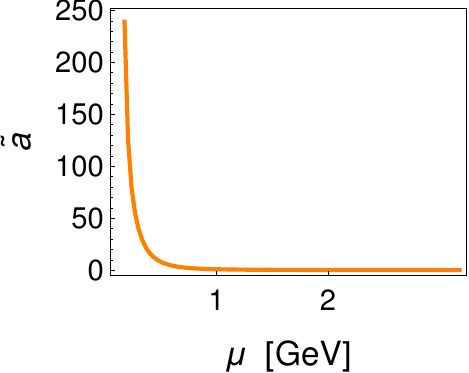}
\includegraphics[width=0.49\columnwidth]{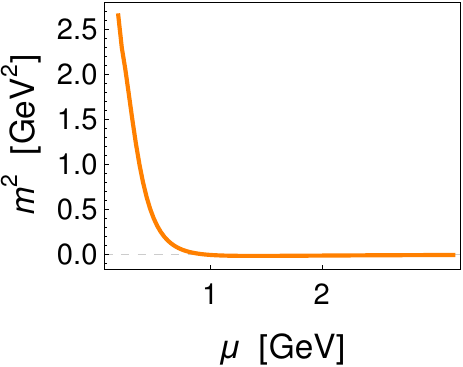}\\
\includegraphics[width=0.49\columnwidth]{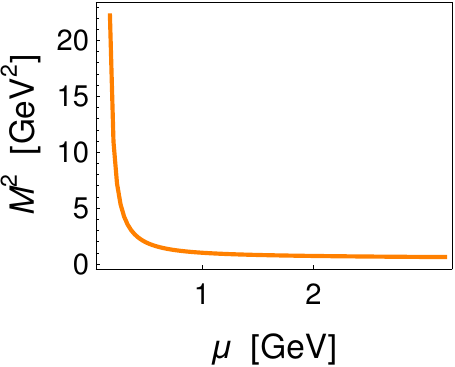}
\includegraphics[width=0.49\columnwidth]{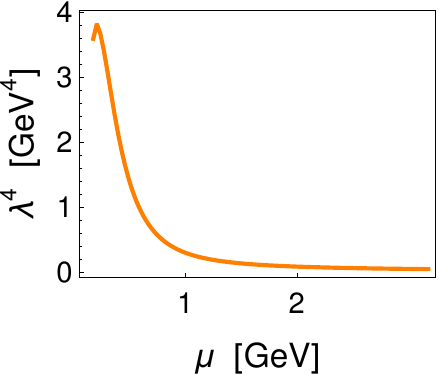}
\caption{{\it IR Landau pole.} Same as Fig.~\ref{fig:trajneg-safe} for
$(\tilde a,m^2,M^2)=(0.9,-0.01,1)$. The coupling has an infrared Landau
pole; $m^2$ crosses zero shortly before. All numbers are given in powers of GeV.}
\label{fig:trajneg-pole}
\end{figure}

\begin{figure}[t]
\centering
\includegraphics[width=0.49\columnwidth]{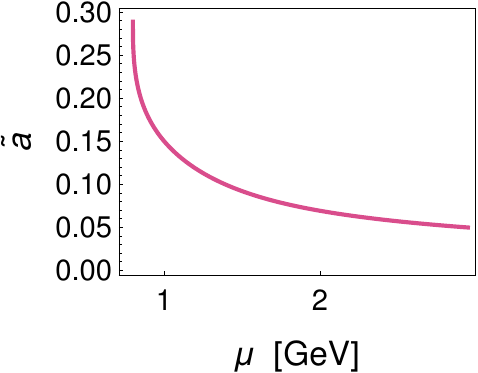}
\includegraphics[width=0.49\columnwidth]{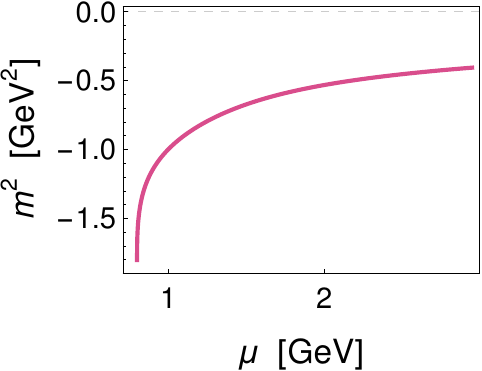}\\
\includegraphics[width=0.49\columnwidth]{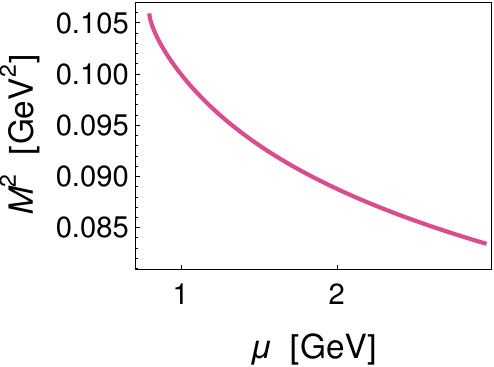}
\includegraphics[width=0.49\columnwidth]{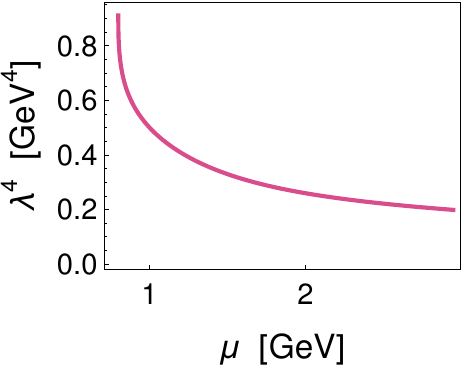}
\caption{{\it Incomplete flow trajectory.} Same as Fig.~\ref{fig:trajneg-safe} for
$(\tilde a,m^2,M^2)=(0.15,-1,0.1)$. The trajectory
reaches the boundary at a finite scale in the infrared, where the
one-loop beta functions stop being real.}
\label{fig:trajneg-out}
\end{figure}

Figures~\ref{fig:trajneg-safe} to \ref{fig:trajneg-out} show one
trajectory of each kind, with initial conditions at $\mu=1$ given by
$(\tilde a,m^2,M^2)=(0.15,-0.01,1)$, $(0.03,-0.1,0.1)$, $(0.9,-0.01,1)$
and $(0.15,-1,0.1)$, again with $\lambda^4M^2=\tilde a/N_c$. 

Towards
the ultraviolet the four are asymptotically free and $m^2$ approaches
zero from below. Towards the infrared they differ. In
Fig.~\ref{fig:trajneg-safe}, $m^2$ changes sign at $\mu\simeq0.4$ GeV and
the trajectory then behaves as the infrared-safe trajectory of
Fig.~\ref{fig:trajIRsafe}: $\tilde a$ decreases logarithmically, $M^2$
freezes and $m^2$ and $\lambda^4$ follow $\tilde a$ to zero. In
Fig.~\ref{fig:trajneg-safeneg} the coupling is too small to change the
sign of $m^2$, which stays negative while $|m^2|$ and $\lambda^4$ go
to zero together with $\tilde a$; the trajectory is infrared safe with
a negative gluon mass at all scales. In Fig.~\ref{fig:trajneg-pole}
$\tilde a$ diverges at a finite scale, as in Fig.~\ref{fig:trajpole},
with $m^2$ crossing zero shortly before. The trajectory of
Fig.~\ref{fig:trajneg-out} starts close to the boundary of the domain
and reaches it at $\mu\simeq0.9$ GeV. 

Leaving aside the trajectories that cross $m^2=0$ in the opposite direction
at very large scales, a complete trajectory is characterized by its
ultraviolet fate, its infrared fate, and the sign of $m^2$: positive at all
scales, negative at all scales, or changing sign once at some scale. The line $m^2=0$ plays no special role: trajectories cross it
transversally, and the only new feature of the negative side is the boundary
of the domain, which adds a fourth possible infrared fate to the three
already present for $m^2>0$.

\section{Conclusions}
\label{sec:conclusions}

In this work we have proposed an infrared-safe scheme for the Refined Gribov-Zwanziger action in the Landau gauge and shown that there are large regions of the parameter space in which perturbation theory around the Gribov horizon background and in the presence of dimension-two condensate masses can remain weakly coupled throughout the entire energy range, from UV to IR. To the best of our knowledge, this corresponds to the first consistent definition of the quantum RGZ action that can span the full energy range, connecting the asymtotically-free UV Yang-Mills behavior to a well-defined perturbation theory in the infrared yielding nontrivial results.

We have studied for the one-loop renormalization group flow
of the Refined Gribov-Zwanziger model in the Landau gauge in the full space of parameters $(g^2,m^2,M^2,\lambda^2)$. The proposed  infrared-safe renormalization scheme is defined so that the identities that
relate the renormalization factors of the auxiliary fields and of the
Gribov parameter to those of the gluon and ghost fields hold exactly,
finite parts included. The only relation that is not imposed on the
finite parts is the one for the gluon mass, which is instead fixed by
a condition on the longitudinal part of the gluon two-point function.
In the Curci-Ferrari limit, the scheme reduces to the known
infrared-safe scheme of that model, but in the RGZ model the two
renormalization conditions regarding the finite part of the $m^2$ Z-factor generate different schemes. The one considered here, involving the longitudinal part of the gluon two-point function, is more compatible with perturbation theory, keeping anomalous dimensions well below one in the UV and IR.

Even though being defined in a four-dimensional parameter space, the flow equations have a simple structure. The nonrenormalization identities
make $\lambda^4M^2/g^2$ an exact invariant, so only three of the four
equations are independent. The flow is defined in the region where the
one-loop anomalous dimensions are real, which is the region where the
tree-level gluon propagator is positive and analytic for all Euclidean momenta.
This region includes negative values of $m^2$, as well as real and complex-conjugate poles in the tree-level propagator. In the whole flow domain, the
ghost anomalous dimension is negative. As a consequence
$M^2$ grows towards the infrared, and no fixed point can have a finite
nonzero value of $\tilde M^2$. Together with the invariant, this means
that there is no fixed point with all four parameters finite and
nonzero. 

We have found four nontrivial fixed points. Three of them lie on the $\tilde M^2=0$ three-dimensional subspace: the Curci-Ferrari fixed point and two new fixed points B and C with
nonvanishing horizon terms and positive (B) or negative (C) gluon-condensate mass squared, $m^2$. Figure \ref{Fig:cube} shows that the CF fixed point is unstable against perturbations with a finite RGZ horizon term, being connected to the bulk fixed point B by a RG trajectory towards the infrared. The IR instability of the CF fixed point is of course also present for perturbations with nonzero auxiliary squared mass $M^2$, due to the negativity of the ghost anomalous dimension. This flow structure suggests, at least for this one-loop approximation, that the quantum dynamics of the RGZ theory favors nontrivial horizon terms and dimension-two condensate masses in the infrared.

We also found that the plane $\tilde m^2=0$ is not
invariant, so that the sign of $m^2$ is not in general preserved by the flow. Except for specific parameter conditions at large running scales $\mu$, the flow tends to prefer the crossing from negative $m^2$ towards positive $m^2$ in the infrared. Even though there are crossings from positive to negative $m^2$ during the flow to the IR, these trajectories usually cross again to positive $m^2$, so that we found no evidence of an initial condition at positive $m^2$ flowing to a negative $m^2$ in the $\mu\to 0$ limit. The opposite behavior is observed and an example is depicted in Fig. \ref{fig:trajneg-safe}.

As in the Curci-Ferrari model, the complete\footnote{As discussed above, for initial conditions with negative $m^2$ and sufficiently large couplings, there are also trajectories that hit in the infrared the boundary of the ill-defined region at a finite running scale; those are considered incomplete trajectories.} trajectories are of four kinds,
asymptotically free or with a Landau pole in the ultraviolet, and
infrared safe or with a Landau pole in the infrared. Along the
infrared-safe trajectories the coupling goes to zero logarithmically,
$m^2$ and $\lambda^4$ go to zero at the same rate, and $M^2$ freezes
at a finite value. Because of the invariant, the Gribov parameter
$\gamma^4$ freezes too. In this sense, it is interesting to note the horizon term does not disappear in the deep infrared, even though the parameters that
control the loop expansion become small.

Overall, it is important to highlight that the properties analyzed here are features of the one-loop approximation in the proposed scheme. Most of the structure of fixed points and the appearance of an ill-defined domain lie on a region where the control parameters of the perturbative expansion are not small. Nevertheless, this study allows us to understand and map the behavior of the flow in the four-dimensional parameter space and reveals regions that are infrared-safe and asymptotically free, including flow trajectories in which the coupling remains small throughout the whole energy range. The existence of those perturbatively well-behaved and nontrivial trajectories is therefore a robust feature within the validity of our approximations. 

Several questions remain open.  We are currently
studying the effect of these flows on the one-loop gluon and ghost
propagators, that is, the renormalization-group improved propagators,
which can be compared with lattice results as has been done in the
Curci-Ferrari model. The two-loop corrections would tell us how stable
the picture found here is. 
An analogous investigation using
the BRST invariant version of the RGZ Lagrangian will probably shed light 
on the behavior of physical observables in different scales. Finally, in the near future we plan to confront the full predictions of this quantum RGZ action to lattice data for different quantities.

\section*{Acknowledgments}
 We thank Urko Reinosa and Nicolás Wschebor for useful discussions related to this work. We acknowledge the financial support from the Program for the Development of Basic Sciences (PEDECIBA) and ANII through grant FCE\_2025\_186497 and FIH\_X\_2025\_1\_190317. L.~F.~Palhares and B.~W.~Mintz are partially supported by CNPq, FAPERJ and CAPES and are part of the Instituto Nacional de Ciência e Tecnologia: Física Nuclear e Aplicações (INCT-FNA), Grant No. 408419/2024-5 (CNPq/MCTI/CAPES/FAPERJ). N. Barrios acknowledges the financial support from the Ministry of Culture and Education of Uruguay, through grant FVF 2023 513. Claude Opus 5.6 (Anthropic) and ChatGPT Astra 6.3 (OpenAI) were used to optimize numerical code and to speed up the verification of results that had been previously obtained without use of AI. The authors take full responsibility for the content of the paper.

\appendix

\section{Feynman rules}\label{app:Feynman-rules}
We work in Euclidean space, in the Landau gauge, with the RGZ action
introduced in the main text. Fields in momentum space are defined by
$\Phi(x)=\int\frac{d^dp}{(2\pi)^d}\,e^{-ip\cdot x}\,\tilde\Phi(p)$, and all
momenta in the vertices are incoming. We use
$\lambda^4=2g^2N_c\gamma^4$, the transverse and longitudinal projectors
$P^T_{\mu\nu}(p)=\delta_{\mu\nu}-p_\mu p_\nu/p^2$ and
$P^L_{\mu\nu}(p)=p_\mu p_\nu/p^2$, and the two poles of the tree-level
gluon propagator,
\begin{equation}
    \mu_\pm^2=\frac12\Big[m^2+M^2\pm\sqrt{(m^2-M^2)^2-4\lambda^4}\,\Big],
    \label{eq:app-poles}
\end{equation}
which satisfy $\mu_+^2+\mu_-^2=m^2+M^2$ and $\mu_+^2\mu_-^2=m^2M^2+\lambda^4$.

Inverting the quadratic part of the action, %
we find:
\begin{align}
    \langle A^a_\mu(p)A^b_\nu(-p)\rangle &=\delta^{ab}P^T_{\mu\nu}(p)\,
    \frac{p^2+M^2}{(p^2+\mu_+^2)(p^2+\mu_-^2)},\nonumber\\
    \langle A^a_\mu(p)\varphi^{bc}_\nu(-p)\rangle &=
    \langle A^a_\mu(p)\bar\varphi^{bc}_\nu(-p)\rangle\nonumber\\
    &=\frac{-ig\gamma^2 f^{abc}\,P^T_{\mu\nu}(p)}{(p^2+\mu_+^2)(p^2+\mu_-^2)},\nonumber\\
    \langle \varphi^{ab}_\mu(p)\varphi^{cd}_\nu(-p)\rangle &=
    \langle \bar\varphi^{ab}_\mu(p)\bar\varphi^{cd}_\nu(-p)\rangle\nonumber\\
    &=\frac{-g^2\gamma^4 f^{abe}f^{cde}\,P^T_{\mu\nu}(p)}{(p^2+M^2)(p^2+\mu_+^2)(p^2+\mu_-^2)},\nonumber\\[2pt]
    \langle \varphi^{ab}_\mu(p)\bar\varphi^{cd}_\nu(-p)\rangle &=
    \frac{\delta^{ac}\delta^{bd}\delta_{\mu\nu}}{p^2+M^2}
    +\langle \varphi^{ab}_\mu(p)\varphi^{cd}_\nu(-p)\rangle,\nonumber\\
    \langle \bar c^a(p) c^b(-p)\rangle &=\frac{\delta^{ab}}{p^2},\nonumber\\
    \langle \omega^{ab}_\mu(p)\omega^{cd}_\nu(-p)\rangle &= \frac{\delta^{ac}\delta^{bd}\delta_{\mu\nu}}{p^2+M^2}.
    \label{eq:app-props}
\end{align}
In the loop integrals it is useful to write each scalar factor as a sum
of simple poles. For the gluon propagator this is
Eq.~\eqref{eq:decomposition}, with
\begin{equation}
    R_\pm=\pm\frac{\mu_\pm^2-M^2}{\mu_+^2-\mu_-^2},\qquad R_++R_-=1 .
\end{equation}

Tree-level vertices can be found by derivating the action, as,
\begin{equation*}
\frac{\delta^nS}{\delta\Phi_1(p_1)\cdots\delta\Phi_n(p_n)}=(2\pi)^d\delta\Big(\sum_ip_i\Big)\,\Gamma^{(0)}_{\Phi_1\cdots\Phi_n},
\end{equation*}
with Grassmann derivatives taken from the left in the order written.
The vertices that enter the one-loop two-point functions are
\begin{align}
    \Gamma^{(0)}_{A^a_\mu A^b_\nu A^c_\rho}&=igf^{abc}\big[\delta_{\mu\nu}(p_1-p_2)_\rho
    +\delta_{\nu\rho}(p_2-p_3)_\mu\nonumber\\
    &\quad+\delta_{\rho\mu}(p_3-p_1)_\nu\big],\nonumber\\
    \Gamma^{(0)}_{A^a_\mu A^b_\nu A^c_\rho A^d_\sigma}&=g^2\big[f^{abe}f^{cde}(\delta_{\mu\rho}\delta_{\nu\sigma}-\delta_{\mu\sigma}\delta_{\nu\rho})\nonumber\\
    &\quad+f^{ace}f^{bde}(\delta_{\mu\nu}\delta_{\rho\sigma}-\delta_{\mu\sigma}\delta_{\nu\rho})\nonumber\\
    &\quad+f^{ade}f^{bce}(\delta_{\mu\nu}\delta_{\rho\sigma}-\delta_{\mu\rho}\delta_{\nu\sigma})\big],\nonumber\\
    \Gamma^{(0)}_{A^a_\mu\bar c^b c^c}&=igf^{abc}\,(p_2)_\mu,\nonumber\\
    \Gamma^{(0)}_{A^a_\mu\bar\varphi^{bc}_\nu\varphi^{de}_\rho}&=igf^{abd}\,\delta^{ce}\delta_{\nu\rho}\,(p_2)_\mu,\nonumber\\
    \Gamma^{(0)}_{A^a_\mu\bar\omega^{bc}_\nu\omega^{de}_\rho}&=-igf^{abd}\,\delta^{ce}\delta_{\nu\rho}\,(p_2)_\mu .
    \label{eq:app-vertices}
\end{align}
Here $p_2$ is the momentum of the antighost $\bar c$, $\bar\varphi$ or
$\bar\omega$.

\bibliography{refs}
\end{document}